\documentclass[10pt,titlepage]{article}

\usepackage{graphicx}%
\usepackage{multirow}%
\usepackage{amsmath,amssymb,amsfonts}%
\usepackage{amsthm}%
\usepackage{mathrsfs}%
\usepackage[title]{appendix}%
\usepackage{xcolor}%
\usepackage{textcomp}%
\usepackage{manyfoot}%
\usepackage{booktabs}%
\usepackage{algorithm}%
\usepackage{algorithmicx}%
\usepackage{algpseudocode}%
\usepackage{listings}%

\usepackage{hyperref}
\hypersetup{colorlinks=true,linkcolor=blue,filecolor=magenta,urlcolor=cyan}

\usepackage{cite}
\RequirePackage[numbers]{natbib}

\newtheorem{theorem}{Theorem}[section]
\newtheorem{corollary}{Corollary}[theorem]
\newtheorem{lemma}[theorem]{Lemma}
\newtheorem{proposition}[theorem]{Proposition}

\newcommand{\RED}[1]{{#1}}
\newcommand{\BLUE}[1]{{#1}}

\renewcommand{\Pr}{P}
\newcommand{\MODEL}{{\bf HPP-HPP($\lambda,\alpha,\beta$)}}

\title{Probabilistic Analysis and Dynamic Prediction of the $H$-Index \RED{for an Idealized} Stochastic Model}
\author{{Edsel A.\ Pe\~na and William Consagra} \\
Department of Statistics \\
University of South Carolina \\
Columbia, SC 29208}

\begin{document}




\maketitle

\abstract{
The $H$-index, introduced by Hirsch in \cite{Hirsch2005} and based on a researcher's citations data, is arguably the most-used single-number summary of the productivity and impact of a researcher. The Web of Science, Scopus, Google Scholar and Semantic Scholar all use the $H$-index in their database of scholars. The $H$-index plays an important role in tenure and promotion decisions in academic settings, and in deciding on professional honors and awards. In this paper we consider an {\em idealized} stochastic model, abbreviated the \MODEL\ model, that accounts for the publication process and the citation processes for each published paper. Under this model, the exact distribution of the $H$-index for a researcher at a given point in time is obtained. The impact of time, publication rate, and citation rate on the $H$-index are also ascertained, as well as the problem of predicting, using a nonparametric prediction interval, the $H$-index of a researcher at some future time, given the publication and citation data up to the current time. \RED{It also enabled a re-examination of a Rule-of-Thumb formula in \cite{yong2014critique} for approximating a researcher's $H$-index given the total number of publications, suggesting that this approximation may not be reasonable in all situations. The \MODEL\ model, also used in \cite{Burrell2007}, may not be realistic owing to the effect of time in a researcher's publication productivity, as well as the phenomenon of the ``rich gets richer'' for citations of papers. However, in the spirit of Box's aphorism that `all models are wrong, but some are useful,' the model enables the examination of the probabilistic and distributional properties of the $H$-index in an ideal situation, thus providing some insights and interpretations of the index.} Some open research problems, such as employing dynamic models with covariates that have been used for recurrent events in event-time analysis which could lead to more realistic models for the $H$-index, or when the publication and the citation data only appear as panel data, are indicated for future research.

\medskip


\medskip


}



\section{Introduction and Motivation}
\label{sec-intro}

The importance of the assessment of the broad impact of the scholarly contributions of a researcher in a research field is of paramount importance for the researcher's personal satisfaction, for purposes of bestowing recognition and awards, for tenure and promotion decisions in academic settings, for comparisons of different researchers and different fields, etc. The $H$-index, which was introduced in \cite{Hirsch2005}, purports to measure such broad impact. It is function of the number of publications and the number of citations of the published papers of a researcher. Hirsch proposed this index as a measure of `the broad impact of an individual's work' and which `avoids all of the disadvantages' of other indices such as the total number of papers; total number of citations; citations per paper; number of ``significant papers''; and the number of citations to each of the $q$-most cited papers. The $H$-index of a researcher equals $h$ if $h$ is the maximum number of published papers with each of these papers having at least $h$ citations. Ever since its introduction, the $H$-index has been the subject of several papers and/or commentaries, such as in \cite{Ball2005}, in \cite{Egghe2006} where an alternative index, called the $G$-index, was proposed, and in \cite{Burrell2007}, among others. Research databases such as the ISI Web of Science \cite{WebOfScience}, Scopus \cite{Scopus}, Google Scholar \cite{GoogleScholar}, and Semantic Scholar \cite{SemanticScholar} all report the $H$-index for an author in their databases. However, \RED{due to their different coverage of journals; their differences in identifying authors and matching citations; or their different time windows and updates}, these databases may report different $H$-values for a given researcher. 

\begin{figure}
\caption{Graphical presentation of the illustrative data, \RED{which was generated from the postulated idealized model,} in the left panel. On the abscissa, the times of publication are indicated; while on the ordinate, the citation times for each paper are indicated. The time period is $[0,20]$. The right panel is a graphical depiction of the calculation of the $H$-index for the data set.}
\label{fig-graph illustrative data}
\centering
\begin{tabular}{cc}
\includegraphics[width=.45\textwidth,height=2in]{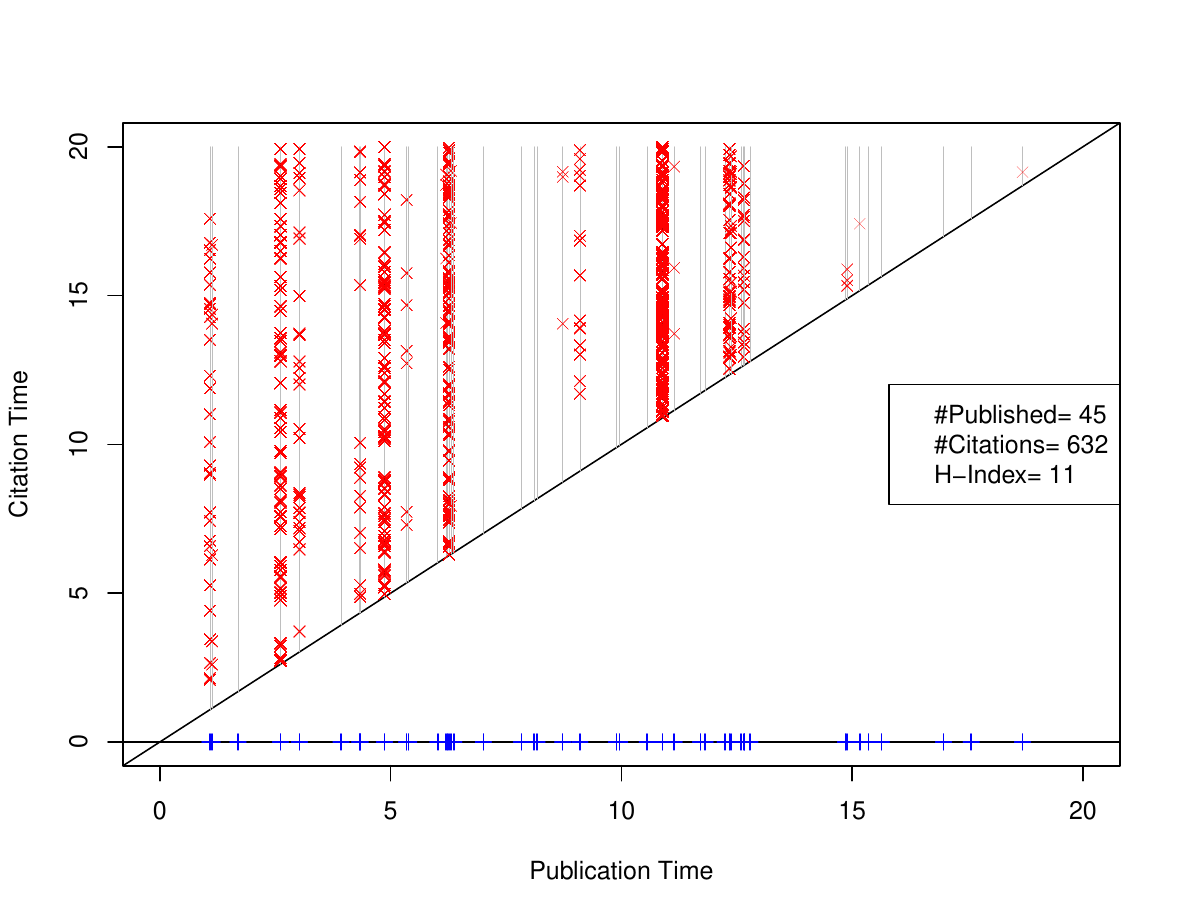} &
\includegraphics[width=.45\textwidth,height=2in]{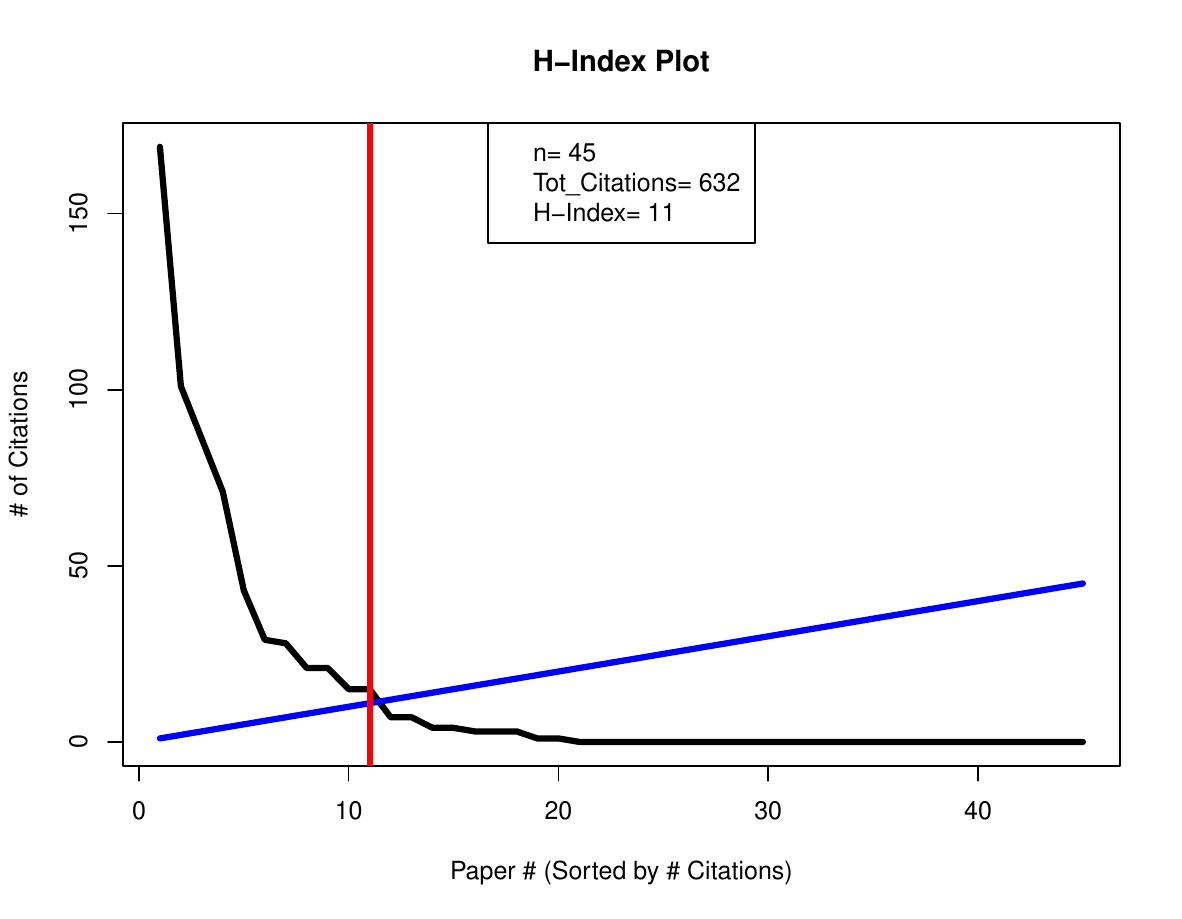}
\end{tabular}
\end{figure}

To demonstrate, Table \ref{table-illustrative data} in Appendix \ref{sec_app - illustrative data} contains an illustrative data set containing the publication number, time of publication, and the number of citation for each publication, \RED{with this data set simulated from the postulated stochastic model to be described in Section \ref{sec-stochastic model}}. This data set is depicted in the left panel of Figure \ref{fig-graph illustrative data}, while the right panel depicts the calculation of the $H$-Index for the data set. Observe that given the number of citations for each paper, the computation of the $H$-index is rather straightforward, which is one of its appealing properties. Nonetheless, it should also be mentioned that the $H$-index has deficiencies as a single measure of research productivity and impact; see, for instance, the papers \cite{Ball2005,Egghe2006,AlonsoEtAl2009,Waltman_Eck_2012,CzarneckaSaltelli2025,yong2014critique}. See also the ten principles in the Leiden Manifesto which provide guidances in the use of numerical metrics for assessing research productivity and impact \cite{LeidenManifesto2015}.

For any researcher, the occurrences of publications are not deterministic but are rather stochastic, as well as the occurrences of the citations of each of the published papers. It is thus imperative to recognize that an observed $H$-index at any given point in time for a researcher is a realization of some random entity. As such, when evaluating the observed value of the $H$-index of a researcher, proper consideration of the uncertainties of this value must be undertaken. For example, suppose that after 20 years as a researcher, the observed $H$-index of this researcher is 30. How much uncertainty accompanies this value? For instance, what is the probability that the $H$-index for this researcher could have exceeded 35? Such questions necessarily entail that the probability distribution of the $H$-index be studied and examined. In Hirsch's \cite{Hirsch2005} paper, a deterministic, hence an unrealistic, model was postulated in order to ascertain some of its mathematical properties. In \cite{Glanzel2006} the mathematical properties of the $H$-index were examined using extremal distribution theory, though the paper did not delve into the issue of uncertainty quantification for the index. The papers \cite{BarsottiLando2017a} and \cite{BarsottiLando2017b} introduced a formula that expresses the $H$-index as an almost-exact function of some basic statistics, a formula which is helpful in predicting the value of the index, at the current time, under incomplete information accrual.

In this paper we examine the {\em exact} distribution of the $H$-index under a simple and {\em idealized} stochastic model for the publication and citation processes. The stochastic model we consider was actually proposed in \cite{Burrell2007}, though in that paper the exact distribution of the $H$-index was not obtained, and it did not also address the question of predicting the value of the $H$-index at some future time, given current information. This stochastic model will enable the examination of the behavior of the index \RED{under this idealized model} and it provides avenues for interpreting the index. More importantly, it could provide a route to the dynamic prediction of the $H$-index in a future time, when given the publication and citation information up to the present time of a researcher, \RED{but again under this idealized model. It will remain to be seen how close or how far the postulated model is to reality based on observed data.}

\BLUE{At this point we recall the aphorism, attributed to George Box, that {\em all models are wrong, but some are useful} \cite{Box1987Empirical}. The model that we postulate will certainly not coincide with reality, but we hope that similarly to, say, the kinetic molecular theory (KMT) of gases which breaks down at high pressure but which is still useful in explaining certain phenomena, that the model considered here could still provide some insights about the behavior of the $H$-index. There are some papers that have proposed more realistic models for the number of citations especially of highly-cited papers, such as \cite{newman2005power,brzezinski2015power} using variants of the power law, Zipf law, Lotka's law, Yule, or log-normal distributions, and \cite{siudem2020three}, which discusses a model combining three dimensions of scientific impact, with one of these dimensions being the phenomenon of a paper or an author possessing the `rich gets richer' property or the Matthew effect, while another dimension pertains to papers where citations accrue in a `totally at random' manner, which is {\em a} situation where the model we consider in this paper may serve as an appropriate model. In Section \ref{sec-limitations} where we discuss limitations of our model, we also mention other possible models that have been introduced in the dynamic modeling of recurrent events in event-time analysis and which may include covariates. However, these more complicated, but possibly more realistic, models usually do not allow an exact analysis, such as obtaining the exact and closed-form distribution of the $H$-index.}


\section{The \MODEL\ Stochastic Model}
\label{sec-stochastic model}

Consider a researcher who is observed over the period $[0,\tau]$, where the time origin $0$ denotes the beginning of the researcher's career, and $\tau$ is a specified time. Let $\{N(t): t \ge 0\}$ be the stochastic process where $N(t)$ is the number of publications up to time $t$. We assume that this process is governed by a homogeneous Poisson process with rate $\lambda$ (an HPP($\lambda$)) (cf., \cite{Res92}). As such $N(\tau)$ will have a Poisson distribution with mean rate of $\lambda \tau$, written as $N(\tau) \sim POI(\lambda\tau)$, so that its probability mass function (PMF) is
$$\Pr\{N(\tau) = k\} =  \frac{\exp(-\lambda\tau) (\lambda\tau)^k}{k!}, k=0,1,2,\ldots.$$
Given $N(\tau) = k$, denote by $0 < S_{(1)} < S_{(2)} < \ldots < S_{(k)} \le \tau$ the successive \RED{(ordered)} times in which the $k$ papers were published. \RED{We point out that our use of the subscript notation $\{(i)\}, i=1,2,\ldots,k,$ will facilitate some distributional results that follow.}
We recall a result concerning HPPs which states that, conditionally on $(\tau,k)$, $(S_{(1)},S_{(2)},\ldots,S_{(k)})$ has the same distribution as $(V_{(1)}, V_{(2)}, \ldots, V_{(k)})$, the order statistics of $(V_1,V_2,\ldots,V_k)$ which are independent and identically distributed (IID) random variables from $U[0,\tau]$, a uniform distribution over $[0,\tau]$ (cf., \cite{Res92,LiuPen2016}). Equivalently, given $(\tau,k)$, 
$$(S_{(1)},S_{(2)},\ldots,S_{(k)}) \stackrel{d}{=} \tau(U_{(1)},U_{(2)},\ldots,U_{(k)})$$
where $(U_{(1)},U_{(2)},\ldots,U_{(k)})$ is the vector of order statistics associated with IID random variables $(U_1,U_2,\ldots,U_k)$ from a standard uniform distribution $U[0,1]$, and where $\stackrel{d}{=}$ means `equal-in-distribution'. 

The next component of our model assumes that the accrual of citations for the \RED{$(i)$th} published paper, \RED{conditionally on $(\eta_{(i)},S_{(i)})$,} follows an HPP($\eta_{(i)}$) \RED{over the time period $[S_{(i)},\infty)$,} where the rate $\eta_{(i)}$ has a gamma distribution with mean $\nu$ and standard deviation $\xi$, or equivalently, it has shape parameter $\alpha = (\nu/\xi)^2$ and scale parameter $\beta = \nu/\xi^2$, denoted by $Ga(\alpha,\beta)$, and that the citation processes for the papers are independent of the publication process $\{N(t)\}$. The rate $\eta_{(i)}$ determines the `health' of the $i$th paper in terms of its ability to garner citations. We further assume, conditional on $(\tau,k)$,  that $\eta_{(1)}, \eta_{(2)}, \ldots, \eta_{(k)}$ are independent of each other, and also that the citation processes for each of the $k$ papers are also independent of each other. \RED{(Here, one may {\em erroneously} conclude that the $\eta_{(1)}, \eta_{(2)}, \ldots, \eta_{(k)}$ will be dependent, but note that these are {\em not} the order statistics of $\{\eta_i, i=1,2,\ldots,k\}$. The $\{(i)\}$s are determined by the publication process $N(\cdot)$ or by the $S_{(i)}, i=1,2,\ldots,k$.)} The $(\nu,\xi)$ or the $(\alpha,\beta)$ parameters governing the generation of the $\eta_i$s are, however, remaining invariant \RED{with respect to $i$}. For $i = 1,2,\ldots,k$, we denote by $\RED{C_{(i)} \equiv}\ C_{(i)}(\tau-S_{(i)})$ the total number of citations \RED{at time $\tau$} for the $i$th paper, which was published at time $S_{(i)}$. Note that the time horizon for the citation process is $\tau - S_{(i)}$ since citations could only start to occur after its publication date which is $S_{(i)}$. Then, given $(\tau,k,S_{()},\eta_{()}$), 
$$C_{(i)}(\tau-S_{(i)})  \sim POI(\eta_{(i)}(\tau - S_{(i)})), i=1,2,\ldots,k,$$
with the abbreviations $S_{()} = (S_{(1)},\ldots,S_{(k)})$, $\eta_{()} = (\eta_{(1)},\ldots,\eta_{(k)})$, and $C_{()} = (C_{(1)},C_{(2)},\ldots,C_{(k)})$.
Given $(\tau,k,S_{()})$, \RED{the total number of citations of all the published papers at time $\tau$ is
\begin{equation}
    \label{total number of citations}
    C_\bullet(\tau) \equiv \sum_{i=1}^k C_{(i)} = \sum_{i=1}^k C_{(i)}(\tau-S_{(i)}); 
\end{equation}
}
whereas, the total number of published papers with at least $l$ citations is
\begin{equation}
    \label{number of papers with at least l citations}
    Q(l|\tau,k,S_{()}) = \sum_{i=1}^k I\{C_{(i)}(\tau - S_{(i)}) \ge l\}, l=0,1,2,\ldots.
\end{equation}
Observe that this is a non-increasing process in $l$, and a non-decreasing process in $\tau$. Given $(\tau,k,S_{()})$, the $H$-index is formally defined via
\begin{equation}
    \label{formal defn of h-index}
    H(\tau) \equiv H(\tau|k,S_{()}) = \max\{l \in \{0,1,2,\ldots,k\}:\ Q(l|\tau,k,S_{()}) \ge l\}.
\end{equation}
In this definition, note that $(k,S_{()})$ are realizations of random entities, hence the observed $H$-index is a realization of a random entity as well. \RED{In addition, note that $C_\bullet(\tau)$, $Q(l|\tau,k,S_{()})$, and $H(\tau|k,S_{()})$ are not {\em functionally} dependent on $\eta_{()}$, but given $\eta_{()}$, their distributions will depend on $\eta_{()}$. At a given time $\tau$, the major observable summary measures are $N(\tau)$, $C_\bullet(\tau)$, and $H(\tau)$. \BLUE{We will be interested in the joint distribution or moments of $(N(\tau),C_\bullet(\tau),H(\tau))$, in particular the marginal distribution of $H(\tau)$.} To obtain the marginal distribution of $H(\tau)$, we will need to un-condition on $(N(\tau),S_{()},\eta_{()},C_{()})$. As such the marginal distribution and moments of $H(\tau)$ will {\em only} depend on $(\tau,\lambda,\nu,\xi)$ or on $(\tau,\lambda,\alpha,\beta)$.} \BLUE{For brevity, we shall refer to the postulated model as the \MODEL\ model.}

\RED{The \MODEL\ model is for {\em one} researcher. This model could be used, however, to create a model for a population of researchers, for example, the population of all research statisticians in the United States. To do so, we need to put a distribution on the parameter $\lambda$ such as a gamma distribution, as well as a distribution on the time parameter $\tau$, possibly also a gamma or a Weibull distribution. However, in this paper, we limit our focus to only {\em one} researcher, and defer dealing with a population model in future work.}

\section{Distribution of $H(\tau)$ under \MODEL}
\label{sec-exact distribution}

To obtain the exact distribution of $H(\tau)$ \RED{under the \MODEL\ model}, the first thing to observe is that, for $l=0,1,2,\ldots,k$,
\begin{eqnarray*}
  Q(l|\tau,k,S_{()}) & = & \sum_{i=1}^k I\{C_{(i)}(\tau - S_{(i)}) \ge l\} \\
  & \stackrel{d}{=} & \sum_{i=1}^k I\{C_{(i)}(\tau(1 - U_{(i)})) \ge l\}    =  \sum_{i=1}^k I\{C_{i}(\tau(1 - U_{i})) \ge l\}.
\end{eqnarray*}
Conditionally on $(\tau,k)$, $C_{i}(\tau(1 - U_{i})), i=1,2,\ldots,k,$ are IID random variables. Let us obtain its common PMF. From the assumptions, we know that, given $(\tau,k,U,\eta)$, it has a Poisson PMF with rate $\tau\eta(1-U)$, that is,
$$\Pr\{C(\tau(1 - U)) = m | \tau,k,U,\eta\} = \frac{\exp\{-\eta\tau(1-U)\}[\eta\tau(1-U)]^m}{m!}, m=0,1,2,\ldots.$$
Defining the beta function and the upper incomplete beta function via
$$B(\alpha,\beta) = \int_0^1 z^{\alpha-1} (1-z)^{\beta -1} dz; \quad
\bar{B}(a;\alpha,\beta) = \int_a^1 z^{\alpha-1} (1-z)^{\beta -1} dz ,\ a \in (0,1],$$
then un-conditioning with respect to $(U,\eta)$, we obtain the following proposition.

\begin{proposition}
\label{prop-dist of citation}
\RED{Under the \MODEL\ model,} if $\tau < \infty$, then for $m=0,1,2,\ldots$,
\begin{eqnarray*}
p(m|\tau) \equiv p(m|\tau,k) & = & \Pr\{C(\tau(1 - U)) = m | \tau,k\} \\ 
& = & \frac{1}{\tau} \left(\frac{\beta}{\alpha + m}\right) 
\frac{\bar{B}(\beta/(\beta+\tau); \alpha-1,m+1)}{B(\alpha,m+1)}.
\end{eqnarray*}
\end{proposition}

\begin{proof}
\RED{For brevity, we write $K = N(\tau)$.} By iterated rule of expectation, we have
\begin{eqnarray*}
   \lefteqn{ \Pr\{C(\tau(1-U))=m|\tau,K\}   } \\
   & = & E\left\{\Pr\{C(\tau(1-U))=m|\tau,K,U,\eta\}|\tau,K\right\}  \\
    & = & E\left\{ \frac{\exp\{-\eta\tau(1-U)\} [\eta\tau(1-U)]^m}{m!}|\tau,K\right\} \\
    & = & E\left\{ \frac{\exp\{-\eta\tau(1-U)\} [\eta\tau(1-U)]^m}{m!}\right\} \\
    & = & \int_0^1 \frac{\beta^\alpha [\tau(1-u)]^m}{m! \Gamma(\alpha)} \int_0^\infty \eta^{m + \alpha-1} e^{-\eta[\beta+\tau(1-u)]} d\eta du \\
    & = & \frac{\Gamma(m+\alpha)}{\Gamma(m+1) \Gamma(\alpha)} \int_0^1 \left[\frac{\beta}{\beta + \tau(1-u)}\right]^\alpha \left[1 - \frac{\beta}{\beta + \tau(1-u)} \right]^m du \\
    & = & \frac{\beta}{\tau(m+\alpha)} \frac{\bar{B}(\beta/(\beta+\tau);\alpha-1,m+1)}{B(\alpha,m+1)}
\end{eqnarray*}
after making the variable substitution 
$w = {\beta}/{[\beta + \tau(1-u)]}.$
\end{proof}

We have the following remarks. First,  if $\tau < \infty$, then $\beta/(\beta + \tau) > 0$, so that even when $\alpha< 1$, $\bar{B}(\beta/(\beta+\alpha);\alpha-1,m+1)$ will still be finite. A numerical integration routine (say in {\tt R} (\cite{R}) such as the function {\tt integrate}) will be needed to compute this value if $\alpha - 1 < 0$. Second, note that the probability $p(m|\tau,k) \equiv \Pr\{C(\tau(1 - U)) = m | \tau,k\}$ does not depend on $k$, so it can be written as $p(m|\tau)$.

Now, letting
$$\bar{P}(l|\tau) = \sum_{m=l}^\infty p(m|\tau) = 1 - \sum_{m=0}^{l-1} p(m|\tau) , l=0,1,2,\ldots,$$
it follows that, given $N(\tau) = k$, the number of papers among these $k$ papers with at least $l$ citations, denoted by $Q(l|\tau,k)$, has distribution
$$Q(l|\tau,k) = \sum_{i=1}^k I\{C_{(i)}(\tau - S_{(i)}) \ge l\} = \sum_{i=1}^k I\{C_{i}(\tau - S_{i}) \ge l\}  \sim BIN(k,\bar{P}(l|\tau)),$$
where $BIN(k,p)$ is the binomial distribution with parameters $(k,p)$.
Since $N(\tau) \sim POI(\lambda \tau)$, un-conditioning with respect to $N(\tau) = K$, we have that, given $\tau$, the number of papers with at least $l$ citations, has PMF
\begin{eqnarray*}
\Pr\{Q(l|\tau) = q|\tau\} & = & \sum_{k=q}^\infty \frac{\exp\{-\lambda \tau\} (\lambda\tau)^k}{k!} 
{k \choose q} [\bar{P}(l|\tau)]^q [1-\bar{P}(l|\tau)]^{k-q} \\
& = & \frac{\exp\{-\lambda\tau \bar{P}(l|\tau)\} [\lambda\tau \bar{P}(l|\tau)]^q}{q!}, q=0,1,2,\ldots,
\end{eqnarray*}
that is, a $POI(\lambda\tau\bar{P}(l|\tau))$.
Finally, from the definition of the $H$-index, we have that
$\{H(\tau) \ge h\} = \{Q(h|\tau) \ge h\}.$
Consequently,
\begin{eqnarray*}
\Pr\{H(\tau) \ge h|\tau\} & = & \Pr\{Q(h|\tau) \ge h|\tau\} 
 =  \sum_{q=h}^\infty \Pr\{Q(h|\tau) = q|\tau\} \\
& = & 1 -  I\{h \ge 1\} \sum_{q=0}^{h-1} \Pr\{Q(h|\tau) = q|\tau\}.
\end{eqnarray*}
As such we obtain the following result about the exact distribution of the $H$-index under the \MODEL\ model.

\begin{theorem}
\label{exact dist of H index}
\RED{Under the \MODEL\ model,} if $\tau < \infty$, then, for $h = 0, 1,2, \ldots,$
\begin{eqnarray*}
        \Pr\{H(\tau) = h|\tau\} & = & \Pr\{Q(h|\tau) \ge h|\tau\} - \Pr\{Q(h+1|\tau) \ge h+1|\tau\} \\ & = & 
        \sum_{q=0}^h \frac{\exp\{-\lambda\tau \bar{P}(h+1|\tau)\} [\lambda\tau \bar{P}(h+1|\tau)]^q}{q!} - \\
        && I\{h \ge 1\} \sum_{q=0}^{h-1} \frac{\exp\{-\lambda\tau \bar{P}(h|\tau)\} [\lambda\tau \bar{P}(h|\tau)]^q}{q!} .
    \end{eqnarray*}
\end{theorem}

\RED{Note that the PMF of $H(\tau)$ is {\bf not} Poisson, though the  probabilities in Theorem \ref{exact dist of H index} could be computed using the {\tt R} object {\tt ppois($k,\lambda$)} which gives the cumulative probability up to $k$ of a Poisson random variable with rate $\lambda$, via
   $$\Pr\{H(\tau) = h|\tau\} = {\tt ppois}(h,\lambda\tau\bar{P}(h+1|\tau) - I\{h \ge 1\} [{\tt ppois}(h-1,\lambda\tau\bar{P}(h|\tau))].$$
%

}

Define also the gamma and the upper incomplete gamma function to be, for an integer $k \ge 1$,
$$\Gamma(k) = (k-1)! = \int_0^\infty v^{k-1} \exp(-v) dv \quad \mbox{and} \quad \Gamma(w;k) = \int_w^\infty v^{k-1} \exp(-v) dv.$$
We recall the identity, for an integer $n \ge 1$,
$$\sum_{j=0}^{n-1} \frac{\exp(-w) w^j}{j!} = \frac{1}{(n-1)!} \int_w^\infty v^{n-1} \exp(-v) dv = \frac{\Gamma(w;n)}{\Gamma(n)}.$$
We obtain an alternative representation of the PMF of $H(\tau)$, in terms of the incomplete gamma function, given in Corollary \ref{cor-PMF H integral} below.

\begin{corollary}
\label{cor-PMF H integral}
\RED{Under the \MODEL\ model,} if $\tau < \infty$, then, for $h=0,1,2,\ldots,$
\begin{eqnarray*}
\lefteqn{\Pr\{H(\tau) = h|\tau\} = } \\
&& \left\{
\begin{array}{lll}
\Gamma(\lambda\tau\bar{P}(1|\tau);1) = \exp\{-\lambda\tau\bar{P}(1|\tau)\} & \mbox{if} & h = 0\\
{\Gamma(\lambda\tau\bar{P}(h+1|\tau);h+1)}/{\Gamma(h+1)} - {\Gamma(\lambda\tau\bar{P}(h|\tau);h)}/{\Gamma(h)} & \mbox{if} & h=1,2,\ldots
\end{array}
\right..
\end{eqnarray*}
\end{corollary}

Observe that these exact probabilities depend only on $(\tau,\lambda,\alpha,\beta)$ or $(\tau,\lambda,\nu,\xi)$. From this PMF of $H(\tau)$, its moments could be obtained, such as its mean, variance, and standard deviation. However, a truly closed-form expressions for the mean, variance and standard deviation of $H(\tau)$ may not be available. One may just compute them via their definitional formulas
$$\mu_{H(\tau)} = \sum_{h=0}^\infty h \Pr\{H(\tau) = h|\tau\};$$
$$\sigma_{H(\tau)}^2 = \left[\sum_{h=0}^\infty h^2 \Pr\{H(\tau) = h|\tau\}\right] - \mu_{H(\tau)} ^2;$$
$$\sigma_{H(\tau)} = +\sqrt{\sigma_{H(\tau)}^2}.$$
Interestingly, in the next section, when we computed the mean, variance, and standard deviation for different values of $(\tau,\nu,\xi)$, we observed that the mean and the variance appear to be linear in $\tau$, with $(\nu,\xi)$ fixed. It  remains a challenge to provide a mathematically rigorous proof that this linearity in $\tau$ of the mean and variance hold true under the \MODEL\ model.

\section{Some Insights and Interpretations}
\label{sec-insights and interpretations}

\begin{figure}
    \caption{Exact PMFs of the $H$-index under different parameter values for the \MODEL\ model. The top panels correspond to $\tau = 20, \lambda = 4, \nu = 4$ and for $\xi=2$ and $\xi = 30$, respectively. The bottom panels correspond to $\tau = 40, \lambda = 4, \nu = 4$ and for $\xi=2$ and $\xi = 30$, respectively. In the legend box for each plot, the mean, variance and standard deviation are also reported.}
    \label{fig-PMFs}
\begin{tabular}{cc}
 \includegraphics[width=.45\textwidth,height=2in]{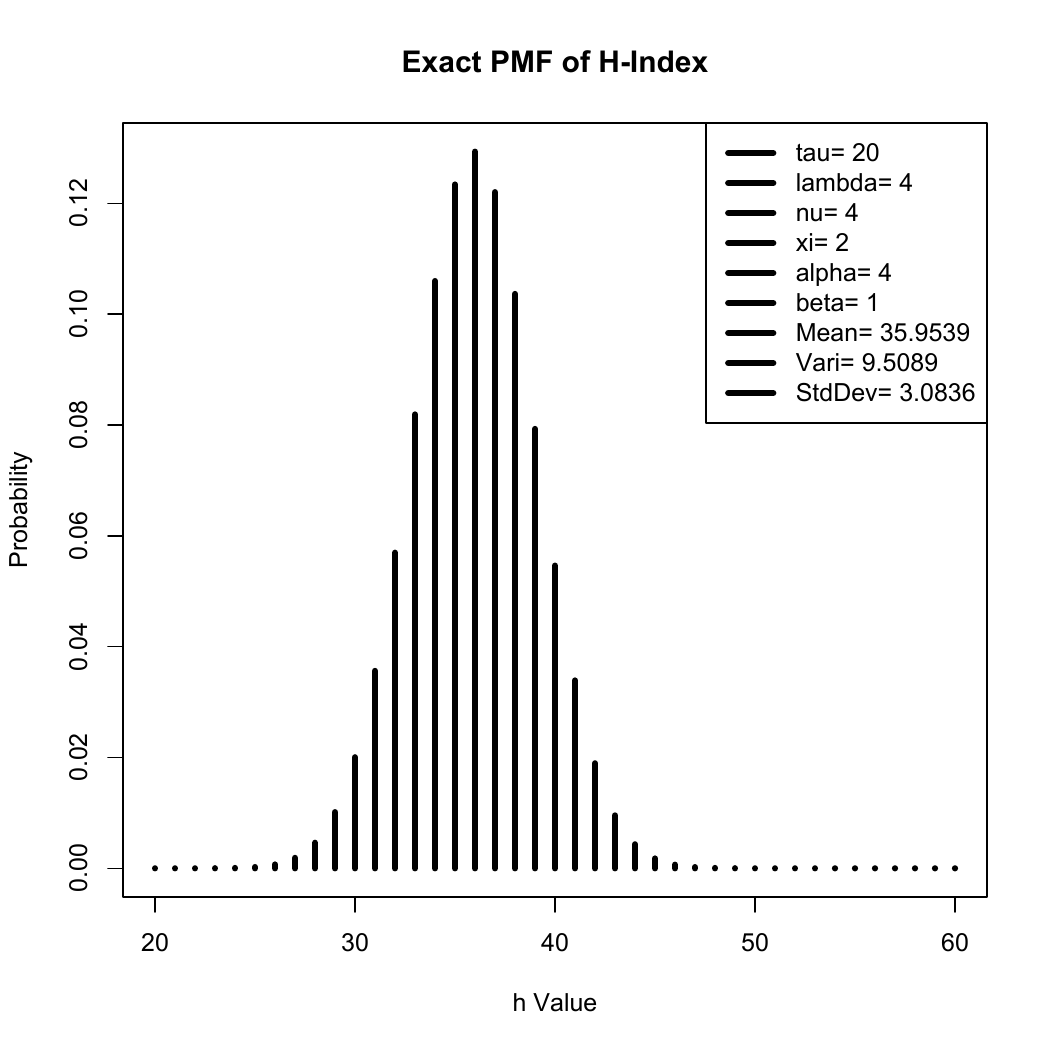}    &  \includegraphics[width=.45\textwidth,height=2in]{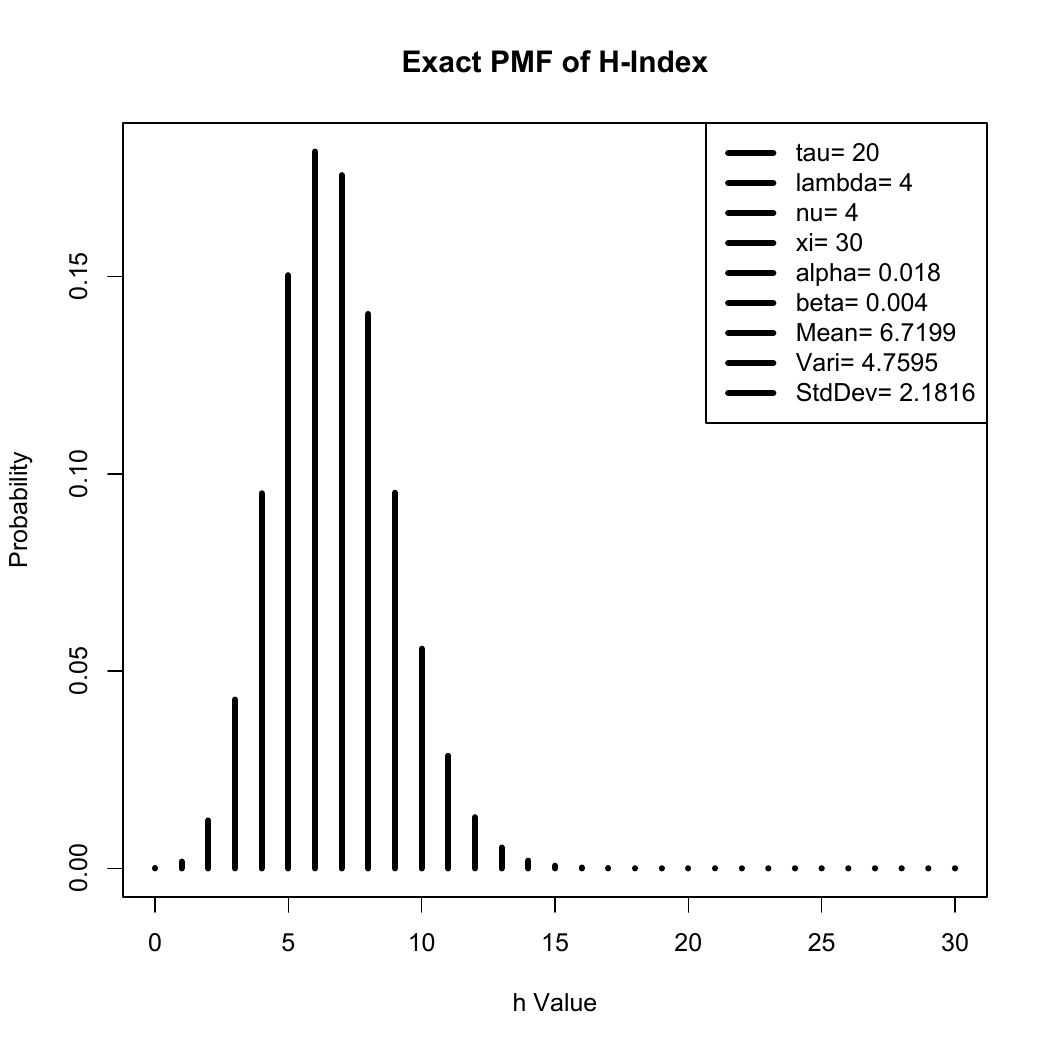}   \\
    \includegraphics[width=.45\textwidth,height=2in]{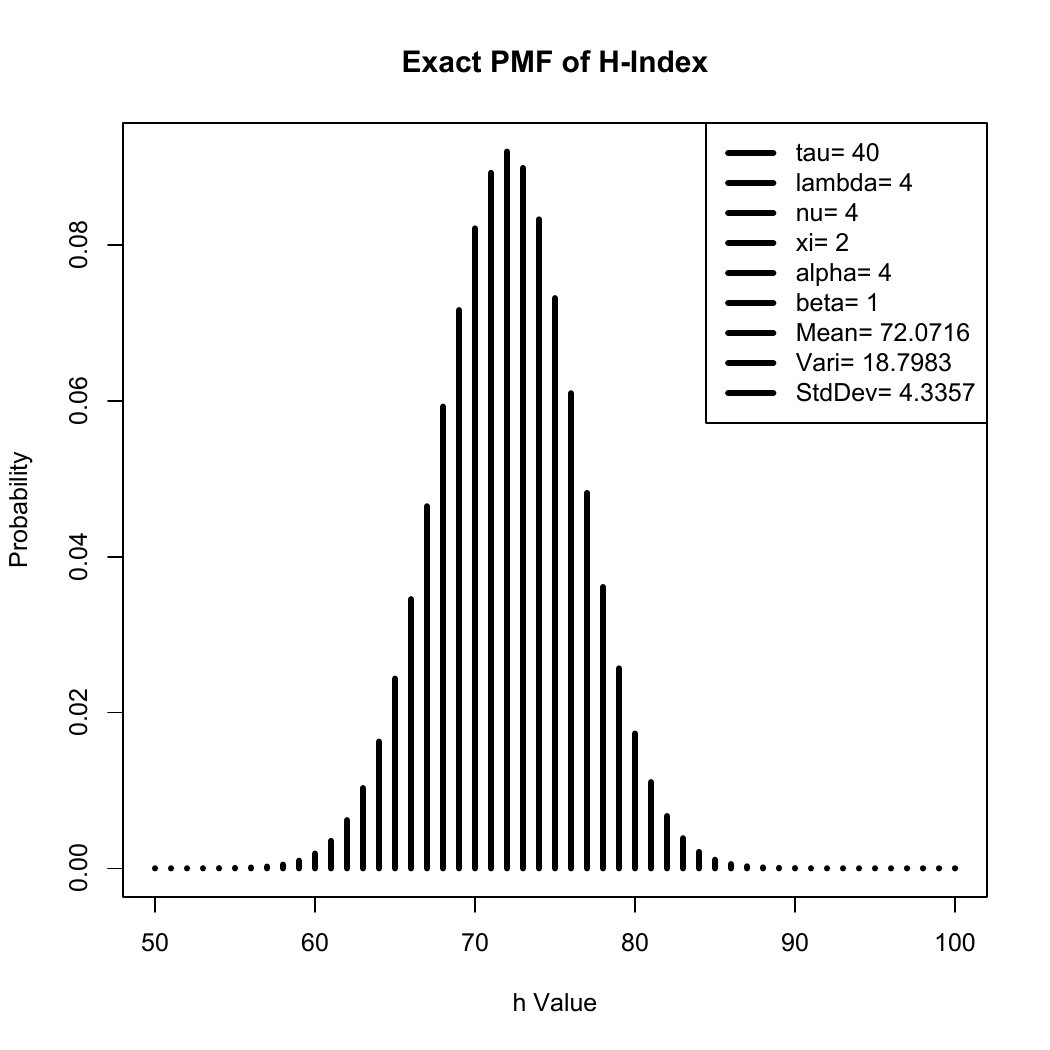}    &  \includegraphics[width=.45\textwidth,height=2in]{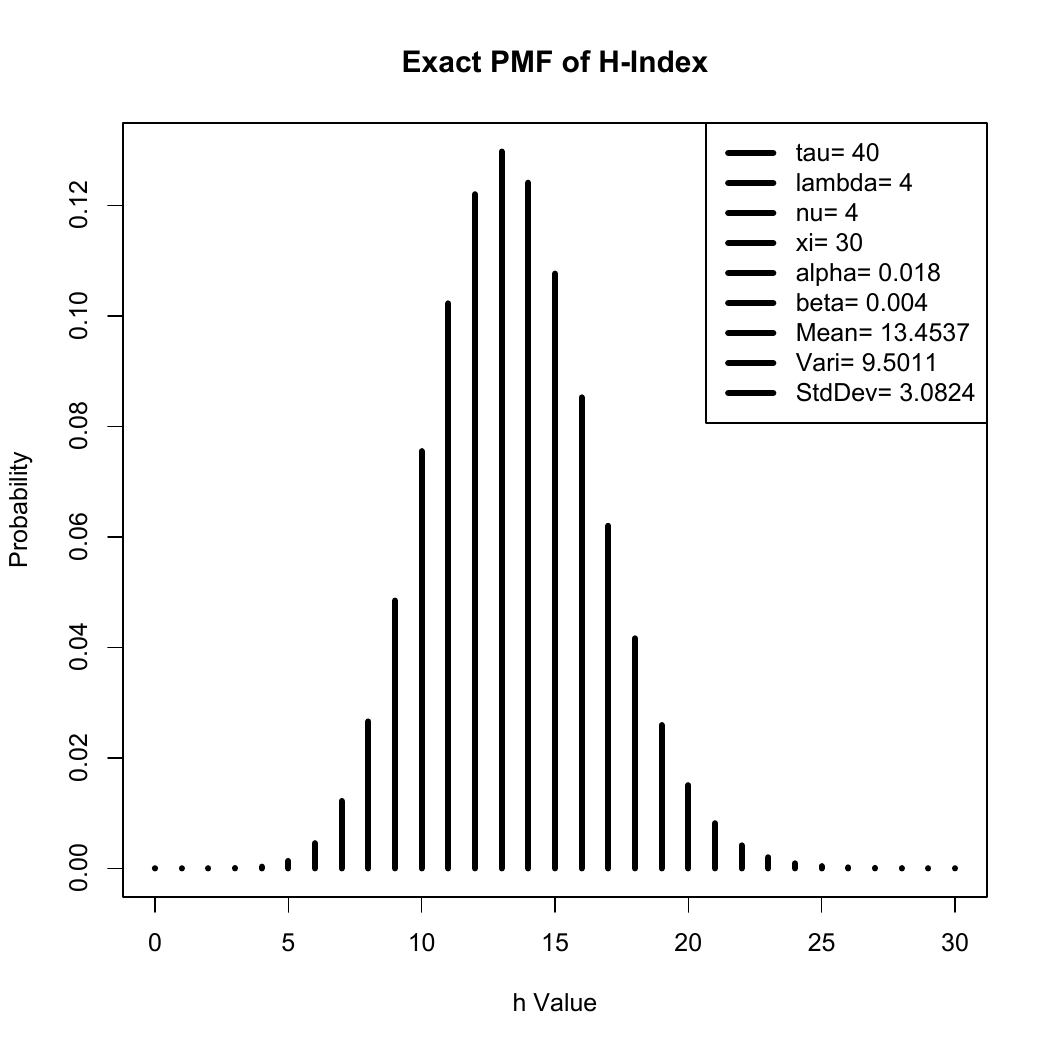}
\end{tabular}
\end{figure}

We present the histograms of the exact PMF of $H(\tau)$ under the \MODEL\ model for different values of $(\tau,\lambda,\nu,\xi)$ in Figure \ref{fig-PMFs}. This is to partly demonstrate the effect of changing $\tau$ and $\xi$.  Recall that $\tau$ determines the length of the observation window, whereas $\xi$ indicates the variability in the citation counts for each paper. The mean citation number per paper is held constant to $\nu = 4$, while the publication rate is also held constant to $\lambda = 4$.

Examining these plots of the PMFs of $H(\tau)$ and their means and variances, we note that the distribution of $H(\tau)$ could be {\em quite different} from the Poisson PMF, since for example we see that for $\tau = 20$, the mean and variance are quite different. This answers a question of whether the distribution of $H(\tau)$ is close to a Poisson distribution. In \cite{CerGiu2014} and \cite{Giudici2024} it was stated that ``a Poisson distribution is a well suited approximation for the distribution of the $h$-index'' under the stochastic model considered in their papers. Evidently, such a Poisson approximation may {\em not} in fact be a good approximation to the true distribution of the $H$-index as demonstrated above under the \MODEL.

\begin{figure}
    \caption{Effect of changing $\tau$ on the mean, variance, and standard deviation of $H(\tau)$ for two different values of $\xi$ under the \MODEL\ model. Top panels are for $\xi = 2$, and bottom panels are for $\xi = 30$. The rate of publication is $\lambda = 4$, while the rate of citation per paper is $\nu = 4$.}
    \label{fig-Effect of tau}
\begin{tabular}{c}
 \includegraphics[width=\textwidth,height=1.5in]{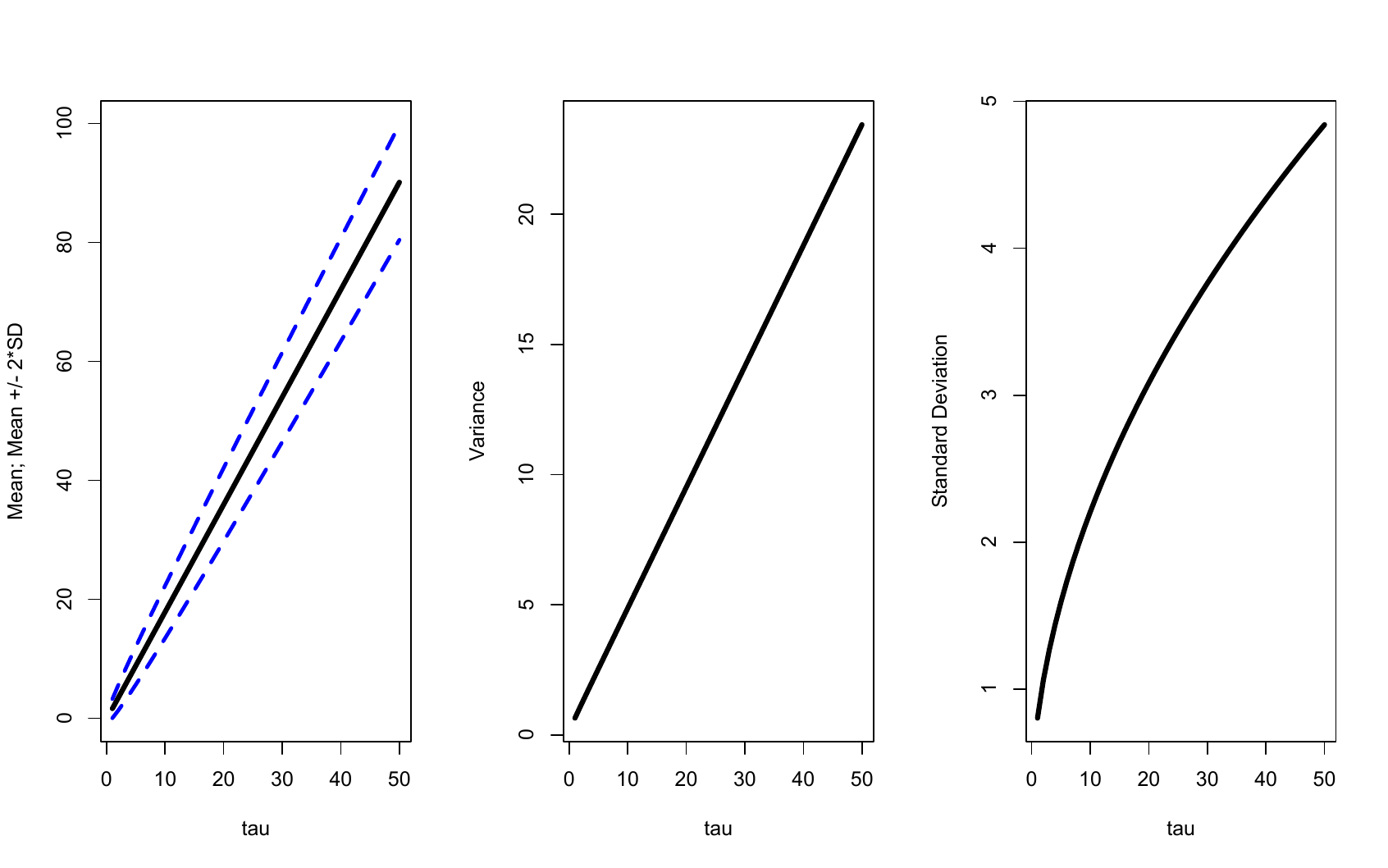}     \\
 \includegraphics[width=\textwidth,height=1.5in]{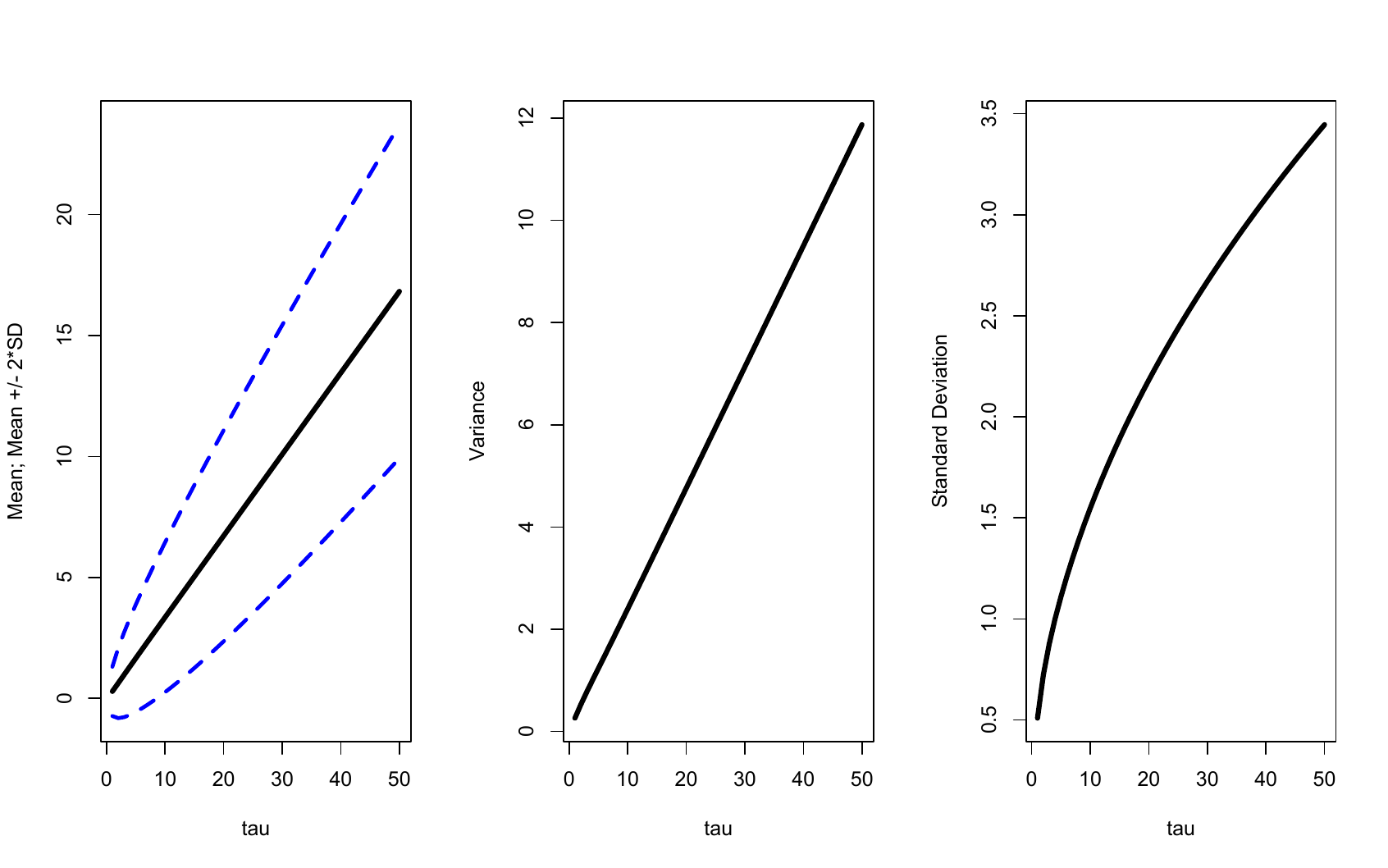} 
\end{tabular}
\end{figure}

\begin{figure}
    \caption{Effect of changing $\xi$ on the mean, variance, and standard deviation of $H(\tau)$ for two different values of $\tau$ under the \MODEL\ model. Top panels are for $\tau = 20$, and bottom panels are for $\tau = 40$. The rate of publication is $\lambda = 4$, while the rate of citation per paper is $\nu = 4$.}
    \label{fig-Effect of xi}
\begin{tabular}{c}
 \includegraphics[width=\textwidth,height=1.5in]{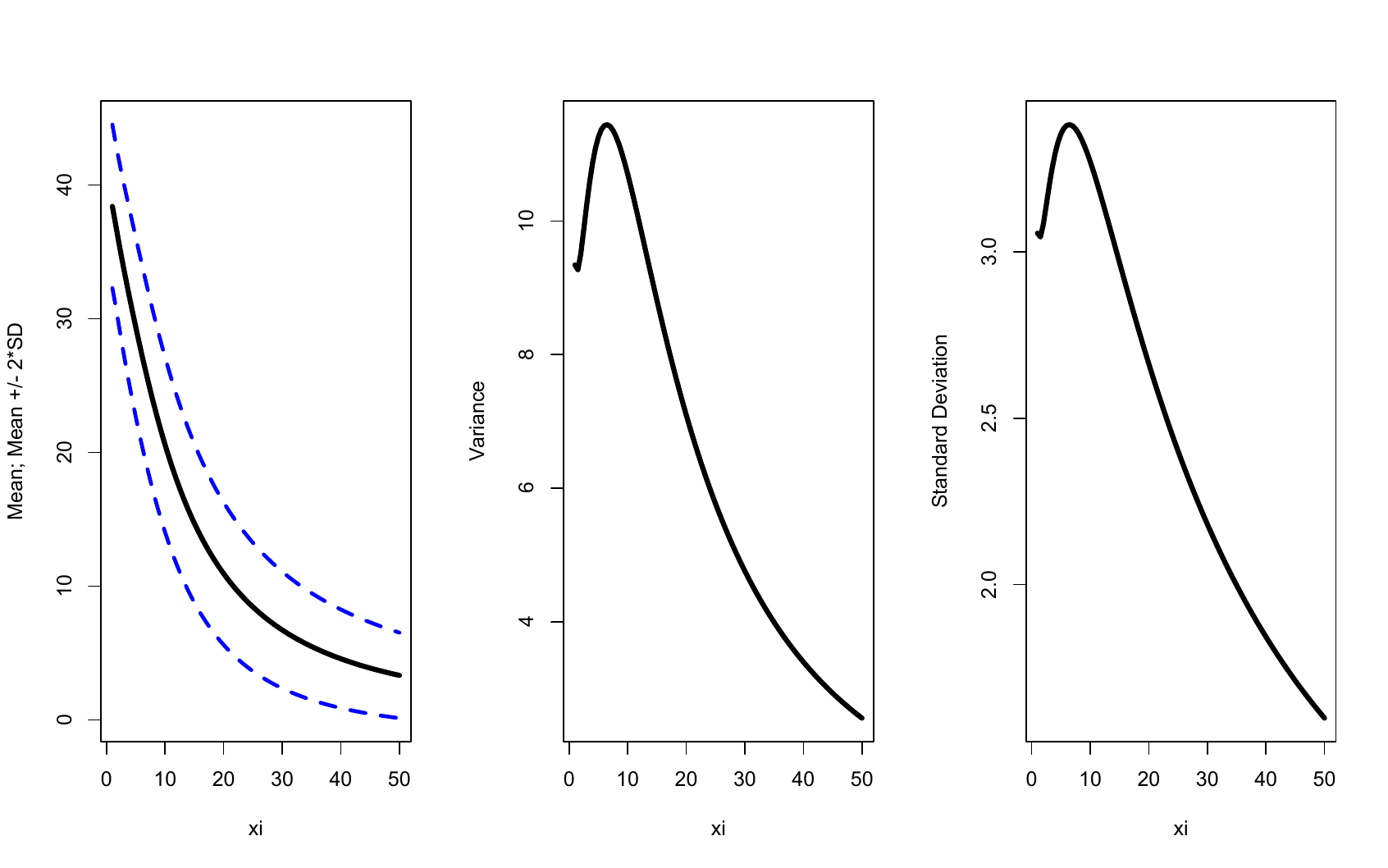}     \\
 \includegraphics[width=\textwidth,height=1.5in]{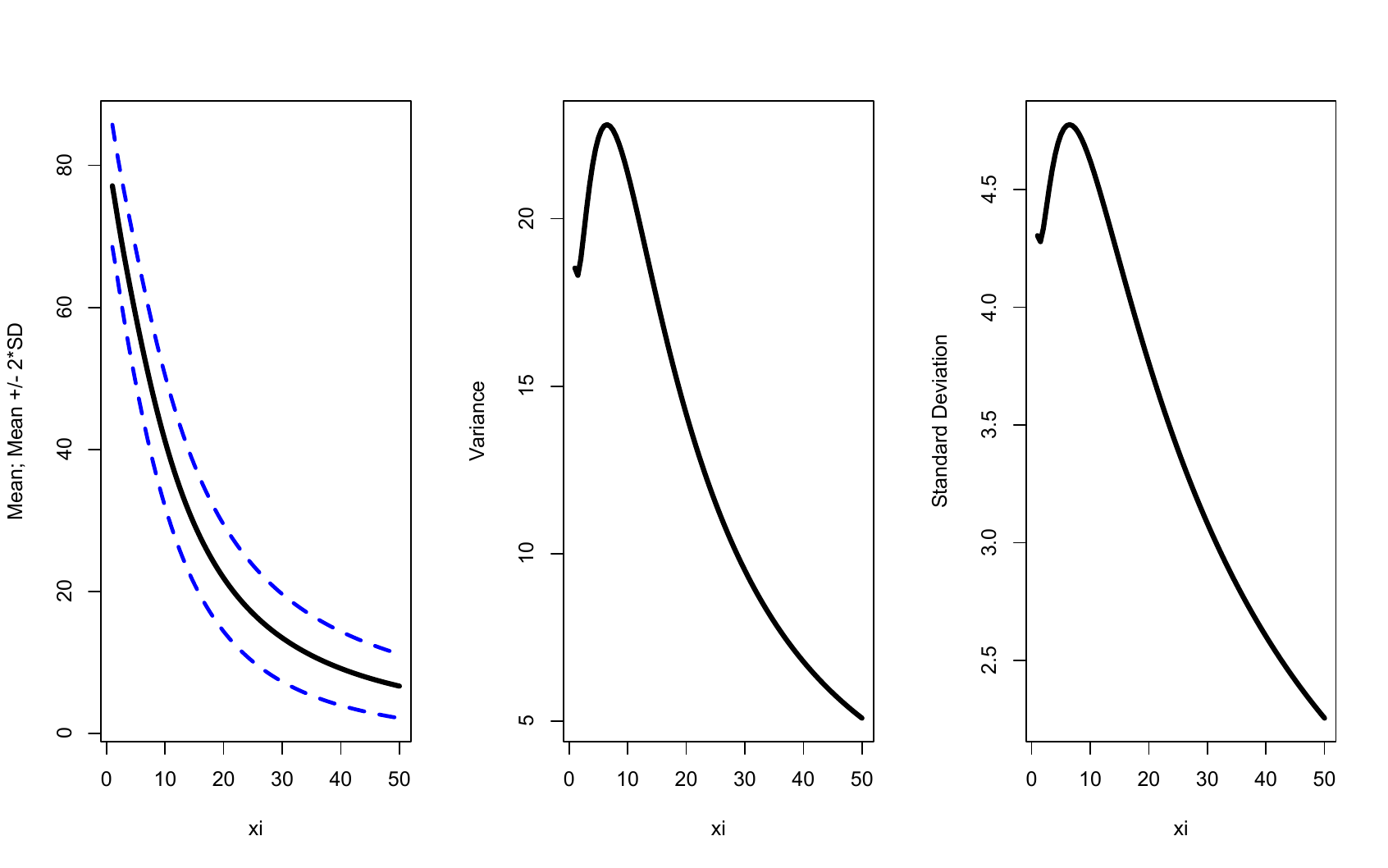} 
\end{tabular}
\end{figure}

Figure \ref{fig-Effect of tau} provides the plots of the mean, variance, and standard deviation of $H(\tau)$ as $\tau$ changes, and for two different values of $\xi$. Both $\lambda$ and $\nu$ were held fixed in all cases. We observe that both the mean and the variance {\em appear to be linear in $\tau$}, with both increasing with $\tau$. Examining the formula for the exact PMF of $H(\tau)$, these linearities in $\tau$ of the mean and the variance appear not transparent, though the same could be said also about the $POI(\lambda\tau)$ PMF, but whose mean and variance both equal to $\lambda\tau$, a linear function of $\tau$. 
Figure \ref{fig-Effect of xi} on the other hand presents plots of the mean, variance, and standard deviation as $\xi$ varies for two different values of $\tau$, again with $\lambda$ and $\nu$ held fixed in all cases. We observe that as $\xi$ increases, the mean of $H(\tau)$ decreases, whereas the variance is neither linear nor monotone in $\xi$. Recall that both the mean rate of publication and the mean rate of citation are held constant, so this indicates that as the variance or standard deviation of the number of citations increases, the $H(\tau)$ tends to decrease, mean-wise. Large values of $\xi$ will lead to some papers having large citation numbers and some having low citation numbers, but this does not necessarily lead to an improvement in the $H$-index; whereas, when $\xi$ is small, then the number of citations of the papers will tend to be closer to each other, and this generally leads to a higher $H$-index.

\begin{figure}
    \caption{Contour plots for the mean of the $H$-index with respect to $(\nu,\xi)$ for given values of $(\tau,\lambda)$: $\tau \in \{20,40\}$ and $\lambda \in \{3,7\}$ under the \MODEL\ model.}
    \label{fig-contours}
\begin{tabular}{cc}
 \includegraphics[width=.45\textwidth,height=2in]{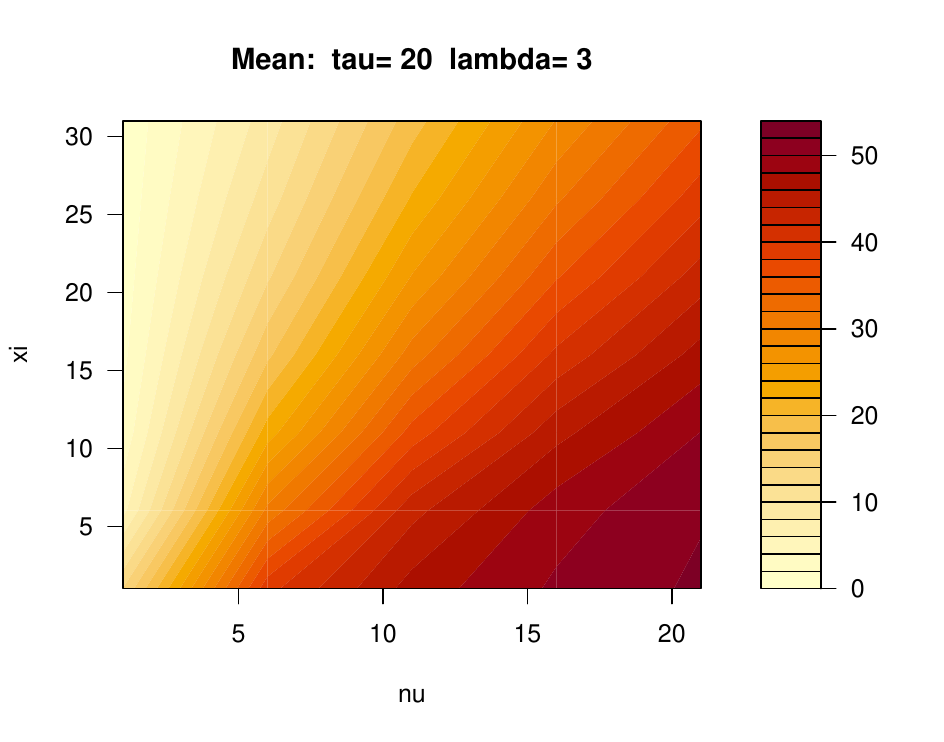}  &   \includegraphics[width=.45\textwidth,height=2in]{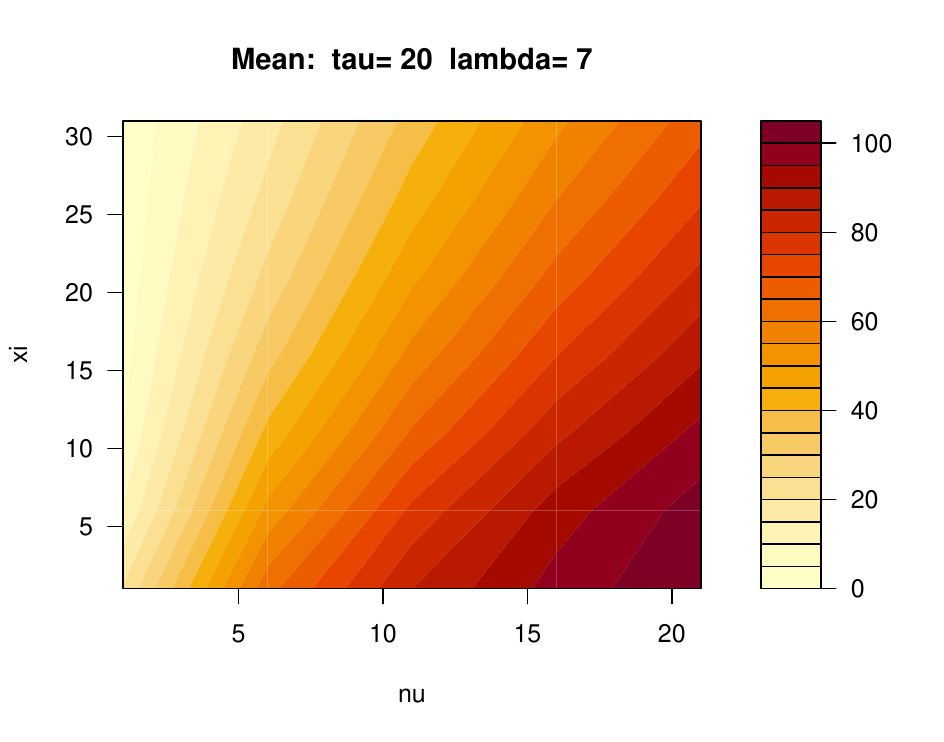}   \\
 \includegraphics[width=.45\textwidth,height=2in]{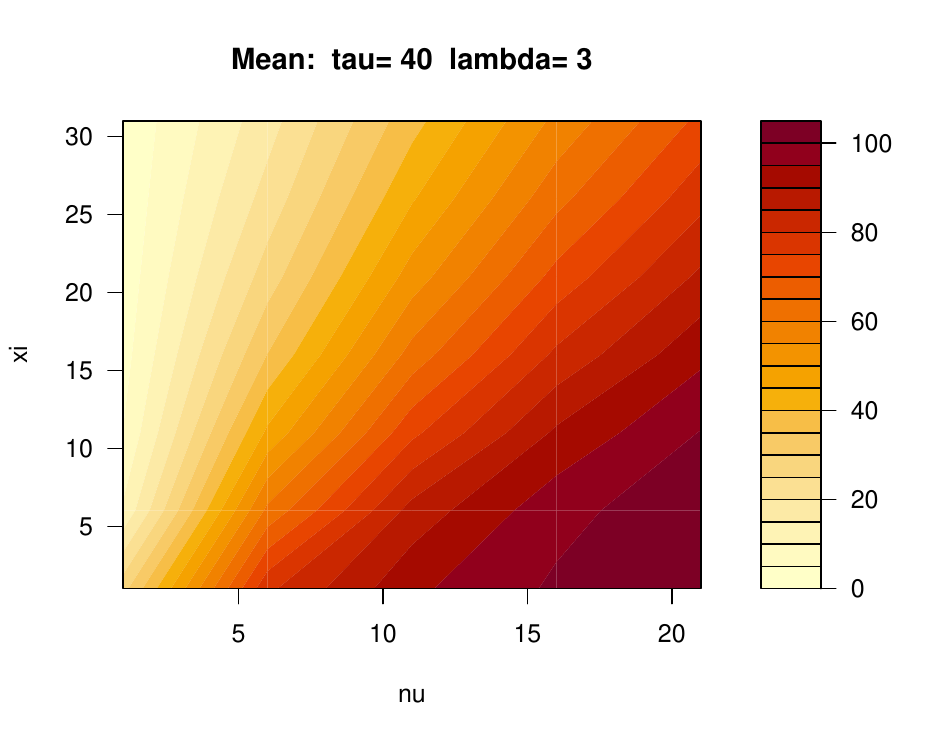}  &   \includegraphics[width=.45\textwidth,height=2in]{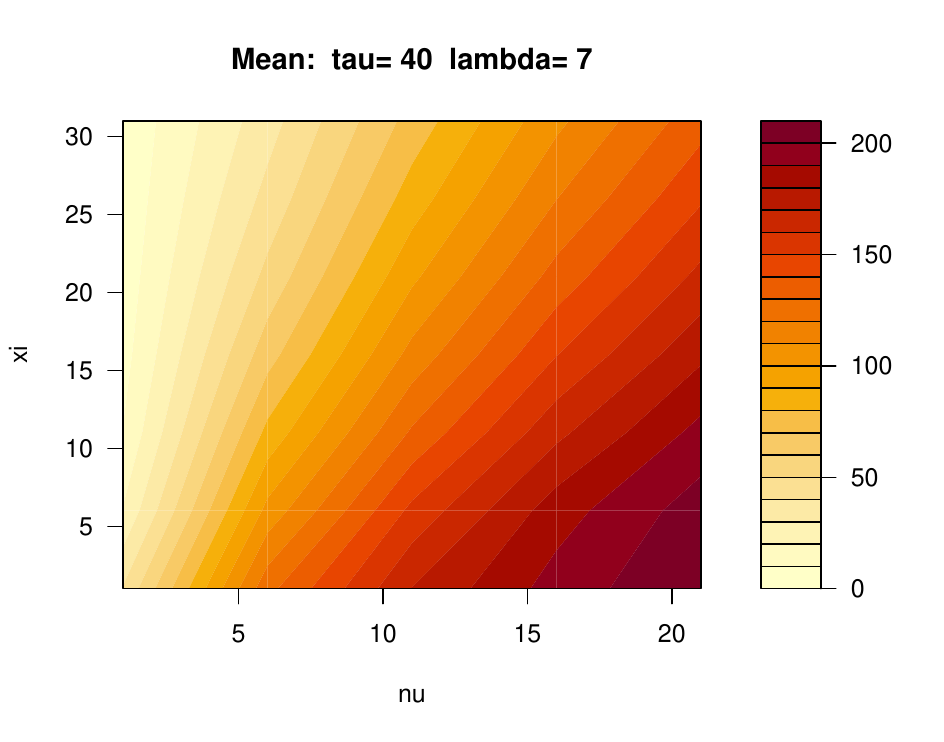} 
 \end{tabular}
\end{figure}

Because we have the exact PMF of the $H$-index under the \MODEL, hence the exact mean, variance, and standard deviation, for a given $(\tau,\lambda)$, we are able to obtain contour plots of the mean, variance, and standard deviation with respect to $(\nu,\xi)$. Figure \ref{fig-contours} presents these contour plots for the mean for given specific values of $(\tau,\lambda)$. These contour plots were created using the {\tt filled.contour} object function in {\tt R} from tables generated of the exact mean of the $H$-index arising from using the exact PMF. The contour plots vividly illustrate that the mean tends to be low (high) when $\nu$ is small (large) and $\xi$ is large (small).

\begin{figure}
    \caption{Simulation results for $\tau=20$, $\xi=2$, $\lambda=4$, and $\nu=4$, with 10000 replications under the \MODEL\ model.}
    \label{fig-simul1}
    \centering\includegraphics[width=.90\textwidth,height=3in]{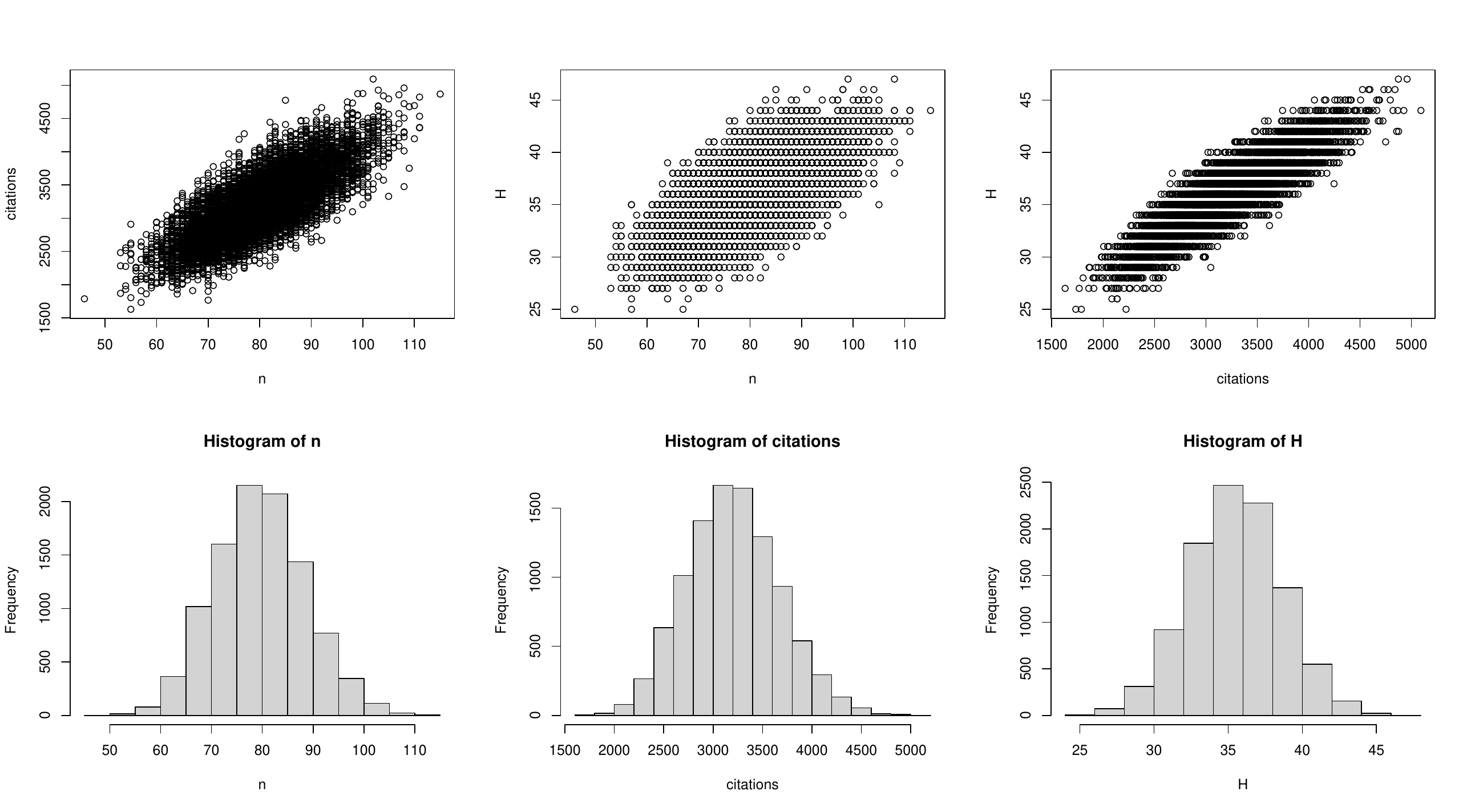}
\end{figure}

\begin{figure}
    \caption{Simulation results for $\tau=20$, $\xi=30$, $\lambda=4$, and $\nu=4$, with 10000 replications under the \MODEL\ model.}
    \label{fig-simul2}
    \centering\includegraphics[width=.90\textwidth,height=3in]{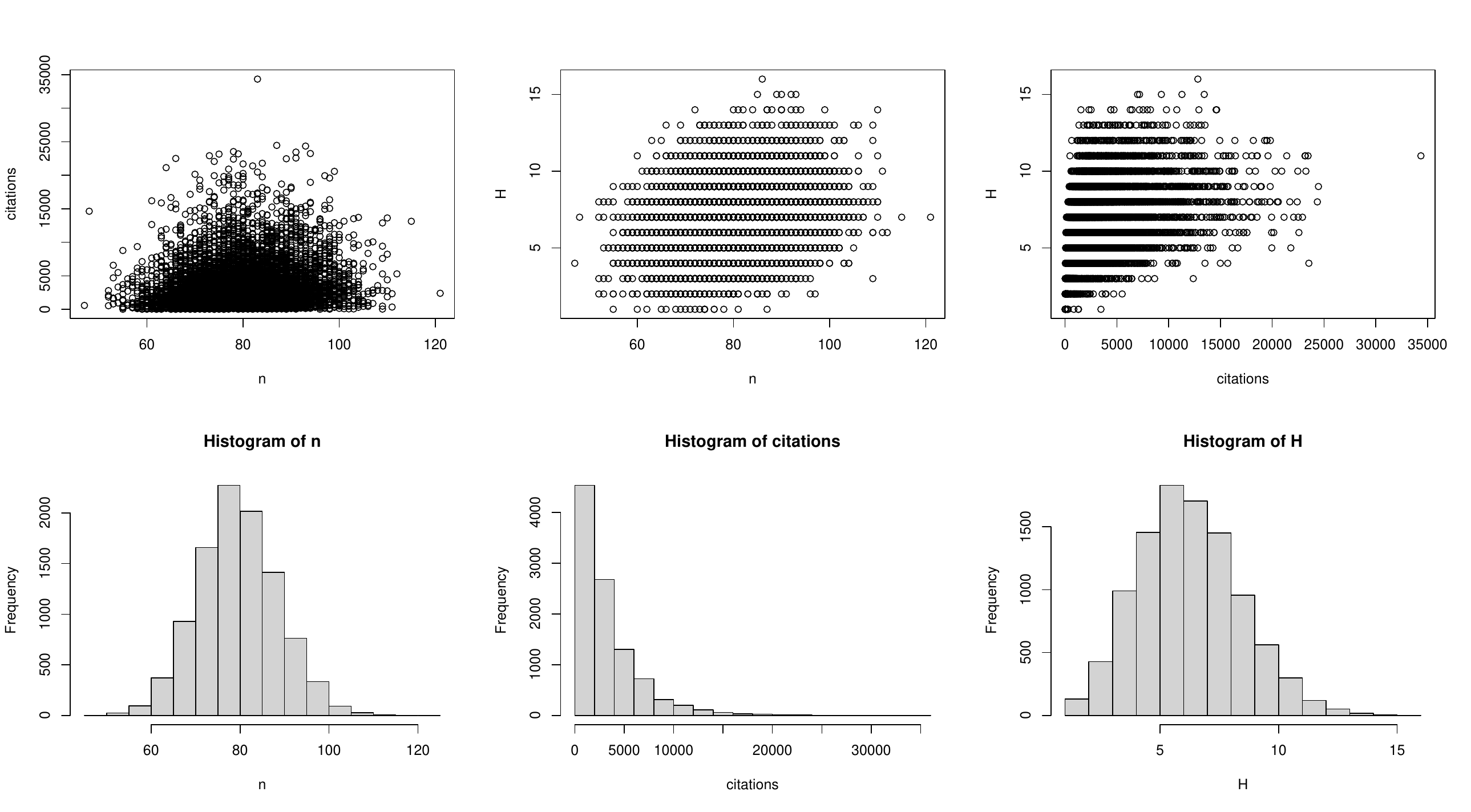}
\end{figure}

\begin{figure}
    \caption{Simulation results for $\tau=40$, $\xi=2$, $\lambda=4$, and $\nu=4$, with 10000 replications  under the \MODEL\ model.}
    \label{fig-simul3}
    \centering\includegraphics[width=.90\textwidth,height=3in]{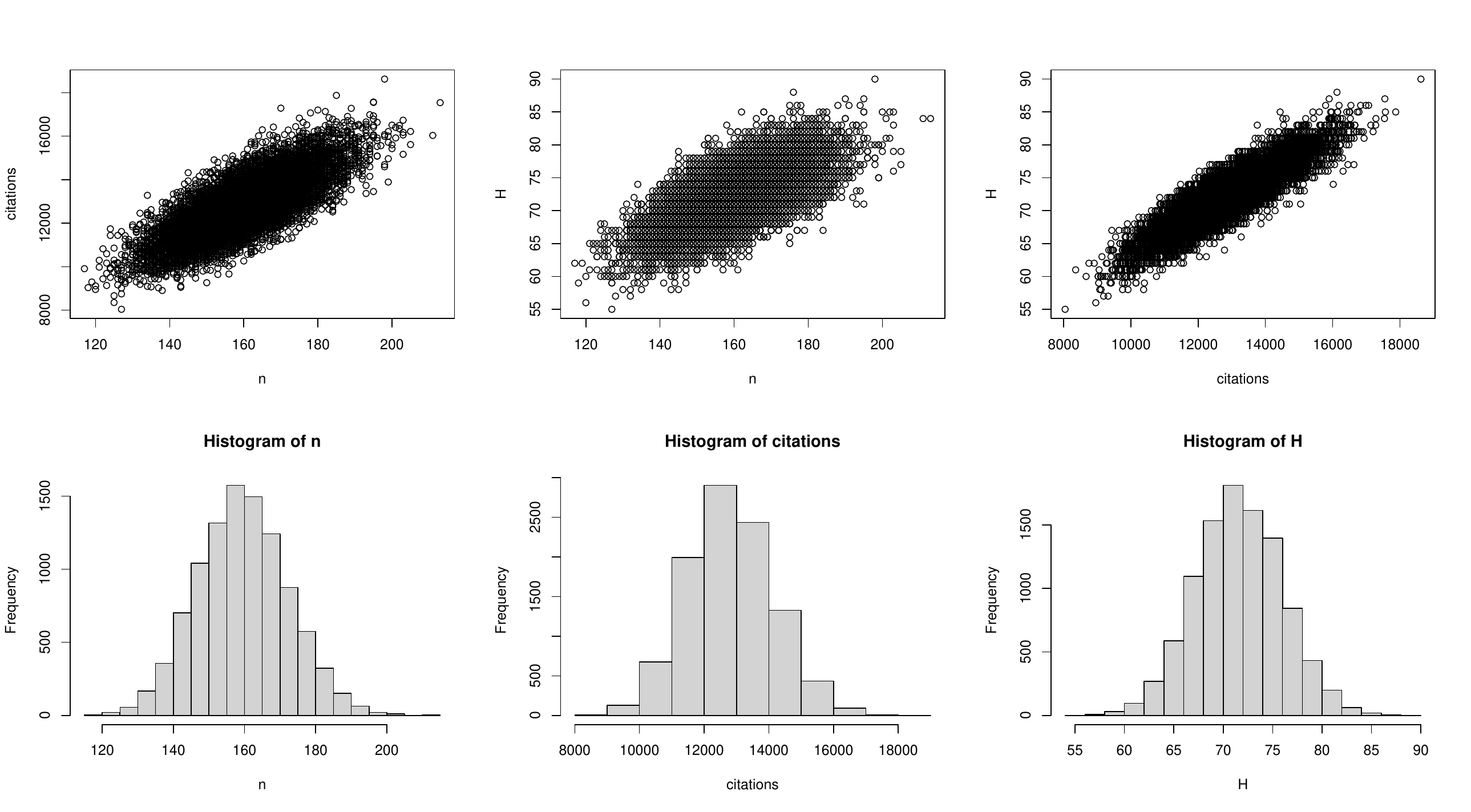}
\end{figure}

\begin{figure}
    \caption{Simulation results for $\tau=40$, $\xi=30$, $\lambda=4$, and $\nu=4$, with 10000 replications under the \MODEL\ model.}
    \label{fig-simul4}
    \centering
    \includegraphics[width=.90\textwidth,height=3in]{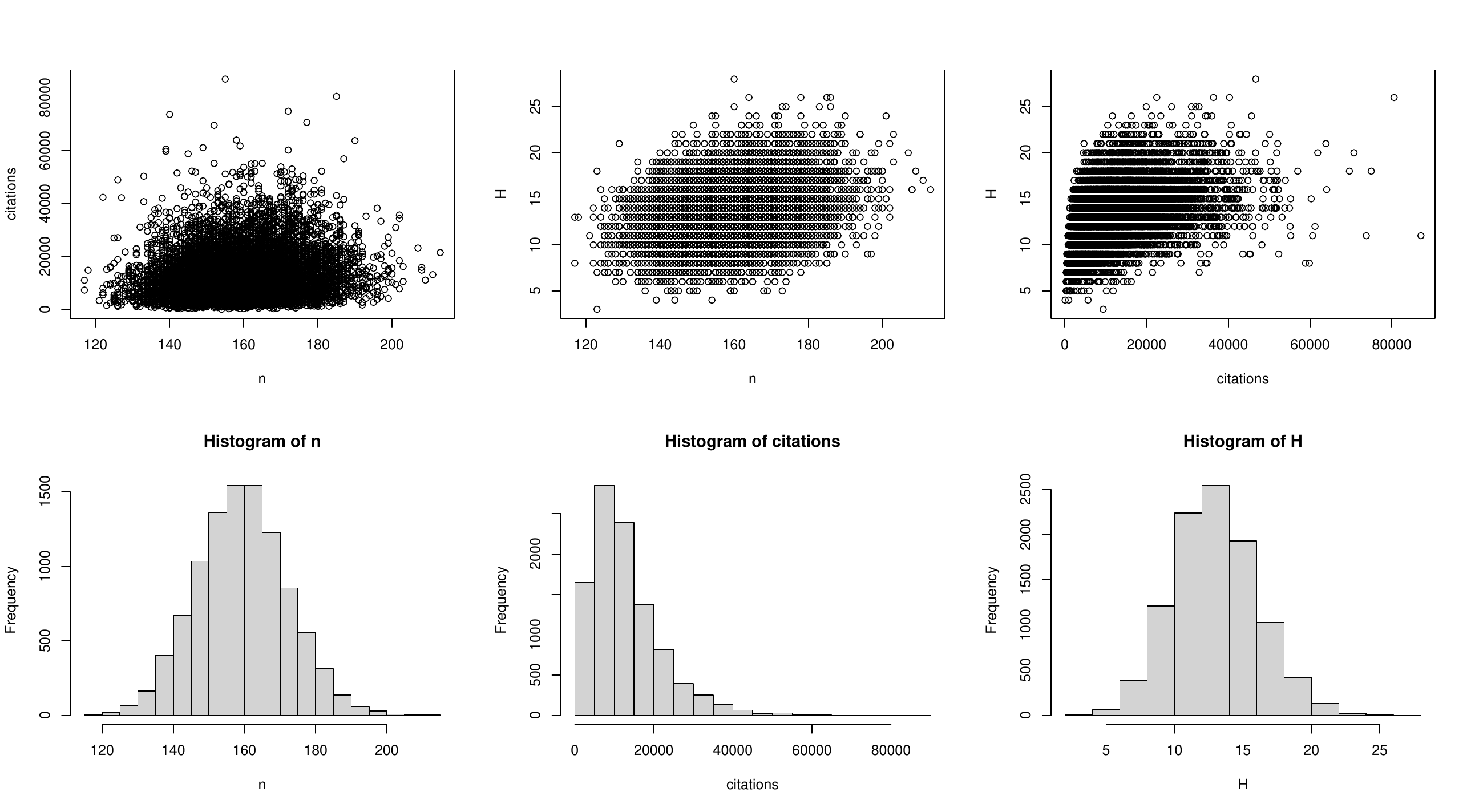}
\end{figure}

We also performed simulation runs under the \MODEL\ model to provide more insights into the relationships among the number of papers published ($n$), the total number of citations (${\tt citations}$), and the $H$-index. Figures \ref{fig-simul1}, \ref{fig-simul2}, \ref{fig-simul3}, and \ref{fig-simul4} provide the plots arising from these simulation runs for $\lambda=4$, $\nu = 4$, and with $\tau \in \{20,40\}$ and $\xi \in \{2,30\}$. The number of simulation runs for each was $M=10000$. The histograms of the $H$-index from each of these runs are extremely consistent with the exact PMFs obtained from the theoretical analysis above. When $\xi = 2$, we observed that the simulated PMFs for $n$, ${\tt citations}$, and $H$ tend to be mound-shaped and close to symmetric, and there appears to be an approximate linear association between $n$ and ${\tt citations}$, between $n$ and $H$, and between ${\tt citations}$ and $H$. When $\xi=30$, however, the histogram of the ${\tt citations}$ is now right-skewed, and the observed {\em linear} association among the pairs of variables does not seem to hold anymore.

\BLUE{We are actually able to obtain exact expressions for the means, variances, and correlation of $N(\tau)$ and $C_\bullet(\tau)$ under the \MODEL\ model. These exact results are contained in the following theorem. {\em However,} we have not (yet) been successful in finding an easily-implementable way of calculating the theoretical correlations between $N(\tau)$ and $H(\tau)$ and between $C_\bullet(\tau)$ and $H(\tau)$. Recall that we are able to obtain the exact mean, variance, and standard deviation of $H(\tau)$ by using the exact PMF of $H(\tau)$ and the definitional formulas of the mean, variance, and standard deviation.

\begin{theorem}
    Under the \MODEL\ model, we have
    %
        $$E[N(\tau)] = Var[N(\tau)] = \lambda\tau;$$
        $$E[C_\bullet(\tau)] =  \frac{\tau^2 \lambda \nu}{2}; \quad
        Var[C_\bullet(\tau)] = (\tau^2 \lambda) \left[ \frac{\nu}{2} + \frac{\tau}{3}(\xi^2 + \nu^2)\right];$$
        $$Cov[N(\tau),C_\bullet(\tau)] = \frac{\tau^2 \lambda \nu}{2};\quad
        Cor[N(\tau),C_\bullet(\tau)] = \frac{\nu/2}{\sqrt{(\nu/\tau) + (1/3)(\xi^2 + \nu^2)}}.$$
\end{theorem}

\begin{proof}
    The results about $N(\tau)$ are immediate since $N(\tau) \sim POI(\lambda\tau)$. We have that $C_\bullet(\tau) = \sum_{i=1}^{N(\tau)} C_{(i)}(\tau - S_{(i)})$, so:
    \begin{eqnarray*}
        E[C_\bullet(\tau)] & = & E\left\{E\left[ C_\bullet(\tau) | N(\tau), \eta_{()}, S_{()}\right]\right\} \\ & = &
        E\left\{E\left[ \sum_{i=1}^{N(\tau)} C_{(i)}(\tau - S_{(i)}) | N(\tau), \eta_{()}, S_{()}  \right]\right\} \\
        & = & E\left\{E\left[ \sum_{i=1}^{N(\tau)} C_{(i)}(\tau - V_{(i)}) | N(\tau), \eta_{()}, V_{()}  \right]\right\} \\
        & = & E\left\{E\left[ \sum_{i=1}^{N(\tau)} C_{(i)}(\tau (1 - U_{(i)}) | N(\tau), \eta_{()}, U_{()}  \right]\right\} \\
        & = & E\left\{ \sum_{i=1}^{N(\tau)} \eta_{(i)} \tau (1-U_{(i)}) \right\}  \\
        &  = & E\left\{ \sum_{i=1}^{N(\tau)} \eta_{i} \tau (1-U_{i}) \right\} \\
         & = &  \tau (\lambda\tau) \nu \left(1-\frac{1}{2} \right) \\
         & = &  \frac{\tau^2 \lambda \nu}{2}.
    \end{eqnarray*}
Similarly, by iterated rule for variance,
\begin{eqnarray*}
     Var[C_\bullet(\tau)] & = & E\left\{Var\left[ C_\bullet(\tau) | N(\tau), \eta_{()}, S_{()}\right]\right\} + 
      Var\left\{E\left[ C_\bullet(\tau) | N(\tau), \eta_{()}, S_{()}\right]\right\} \\
        & = &  E\left\{ \sum_{i=1}^{N(\tau)} \eta_{(i)} (\tau - S_{(i)}) \right\} +  Var\left\{ \sum_{i=1}^{N(\tau)} \eta_{(i)} (\tau - S_{(i)}) \right\} \\
        & = & E\left\{ \sum_{i=1}^{N(\tau)} \eta_{i} (\tau - \tau U_{i}) \right\} +  Var\left\{ \sum_{i=1}^{N(\tau)} \eta_{i} (\tau - \tau U_{i}) \right\} \\
        & = & \tau E\left\{ \sum_{i=1}^{N(\tau)} \eta_{i} (1 -  U_{i}) \right\} +  \tau^2 Var\left\{ \sum_{i=1}^{N(\tau)} \eta_{i} (1 -  U_{i}) \right\} \\
        & = & \frac{\tau^2 \lambda \nu}{2} + \tau^2 Var\left\{\sum_{i=1}^{N(\tau)} \eta_i U_i\right\}.
\end{eqnarray*}
Next, again using the iterated variance rule,
\begin{eqnarray*}
Var\left\{\sum_{i=1}^{N(\tau)} \eta_i U_i\right\} & = & 
E\left\{Var\left[\sum_{i=1}^{N(\tau)} \eta_i U_i | N(\tau) \right]\right\} + Var\left\{E\left[\sum_{i=1}^{N(\tau)} \eta_i U_i | N(\tau) \right]\right\} \\
& = & E\{N(tau) Var(\eta U)\} + Var\{N(\tau) \nu/2\} \\
& = & (\lambda \tau) Var(\eta U) + \frac{\nu^2}{4} (\lambda\tau)
\end{eqnarray*}
 and since
 \begin{eqnarray*}
 Var(\eta U) & = & E(\eta^2 U^2) - [E(\eta U)]^2 
  =  E(\eta^2) E(U^2) - (\nu/2)^2 \\
  & = &  (Var(\eta) [E(\eta)]^2) (Var(U) + [E(\eta)]^2) - \frac{\nu^2}{4} 
  =  (\xi^2 \nu^2) \left(\frac{1}{12} + \frac{1}{4}\right) - \frac{\nu^2}{4} \\
 & = &  (\xi^2 + \nu^2) \left(\frac{1}{3}\right) - \frac{\nu^2}{4} 
  =  \frac{4\xi^2 + \nu^2}{12}
 \end{eqnarray*}
 then 
 \begin{eqnarray*}
 Var\left\{\sum_{i=1}^{N(\tau)} \eta_i U_i\right\} & = & \frac{(\lambda\tau)}{12}(4\xi^2 + \nu^2)  + \frac{\nu^2}{4} (\lambda\tau)  = \frac{(\lambda\tau)}{3}(\xi^2 + \nu^2).
 \end{eqnarray*}
 Therefore, finally we get
 \begin{eqnarray*}
 Var[C_\bullet(\tau)] =  \frac{\tau^2 \lambda \nu}{2} + \tau^2 \frac{(\lambda\tau)}{3}(\xi^2 + \nu^2) = (\tau^2\lambda)\left[\frac{\nu}{2} + \frac{\tau}{3}(\xi^2 + \nu^2)\right].
 \end{eqnarray*}

 The covariance between $N(\tau)$ and $C_\bullet(\tau)$ is obtained by using the iterated rule via
 \begin{eqnarray*}
 Cov[N(\tau),C_\bullet(\tau)] & = & E\left\{ Cov[N(\tau),C_\bullet(\tau) | N(\tau)]\right\} + Cov[N(\tau), E(C_\bullet(\tau) | N(\tau)] \\
 & = & Cov\left[N(\tau),\frac{\tau N(\tau) \alpha}{2\beta}\right] 
  =  \frac{\tau\alpha}{2\beta} Var[N(\tau)] \\ 
  & = & \frac{\tau\alpha}{2\beta} (\lambda \tau) = \frac{\tau^2\lambda\alpha}{2\beta} = \frac{\tau^2\lambda\nu}{2}.
 \end{eqnarray*}
 The correlation between $N(\tau)$ and $C_\bullet(\tau)$ therefore equals
 \begin{eqnarray*}
 Cor[N(\tau),C_\bullet(tau)] & = &
 \frac{\tau^2 \lambda \nu/2}{\sqrt{(\tau\lambda)(\tau^2\lambda)[\nu/2 + (\tau/3)(\xi^2 + \nu^2)]}} \\
 & = & \frac{(\nu/2)}{\sqrt{(\nu/\tau) + (1/3)(\xi^2 + \nu^2)}}.
 \end{eqnarray*}
 This completes the proof of the theorem.
\end{proof}

Table \ref{table: empirical and theoretical comparisons} demonstrates the excellent agreement between the theoretical and empirical results for the means, standard deviations, and correlations of $N(\tau)$, $C_\bullet(\tau)$, and $H(\tau)$ for two sets of parameter values under the \MODEL\ model. One observes that when $\xi$ is large, then the correlations decrease significantly. In fact one could ask whether the $H$-index could be well-predicted from the values of the number of publications ($N(\tau)$) and the total number of citations ($C_\bullet(\tau)$) of a researcher. Using the \MODEL\ model, we are able to examine this question in the context of simply using a multiple linear regression model. Table \ref{table: coefficient of determinations} presents the multiple coefficient of determination ($R^2$) based on {\em linearly} regressing $H(\tau)$ with respect to $(N(\tau),C_\bullet(\tau))$ for four sets of parameter values. These are based on 100,000 simulation replications under the \MODEL\ model. We observe that $C_\bullet(\tau)$ appears to be a better predictor than $N(\tau)$ for predicting $H(\tau)$, if one uses a linear regression model. There is a slight improvement when using both of the predictors for the case of $\xi = 30$. When $\xi=2$, the $R^2$ coefficients are somewhat high (70\% to 80\% range) when using the $C_\bullet(\tau)$ predictor, but using both predictors did not change the $R^2$. When $\xi = 30$, however, the $R^2$ are rather low (in the 15\% to 25\% range). Of course, it is conceivable that a non-linear predictor, such as a neural network, may improve predictive performance, but we have not explored this possibility in much detail. For the case of $\tau=20,\lambda=4,\nu=4,\xi=2$ parameter set, we fitted a lowess curve using the two predictors via the {\tt loess} {\tt R} object, and the resulting $R^2$ was equal to .7738, which is very slightly higher than the .7712 from the multiple linear regression model.

\begin{table}[h]
    \centering
        \caption{Comparison of empirical and theoretical means, standard deviations, and correlations of $N(\tau)$, $C_\bullet(\tau)$, and $H(\tau)$ under the \MODEL\ model for two sets of parameter values. The empirical results are based 100,000 simulation replications. Note that $\nu = \alpha/\beta$ and $\xi^2 = \alpha/\beta^2$.}
    \label{table: empirical and theoretical comparisons}
    \begin{tabular}{||c|c||c|c|c||} \hline\hline
    \multicolumn{5}{||c||}{$\tau = 20, \lambda = 4, \nu = 4, \xi = 2$} \\ \hline
&& {$N(\tau)$} & $C_\bullet(\tau)$ & $H(\tau)$ \\ \hline
Means & Empirical & 80.00 & 3200.32 & 35.95 \\
 & Theoretical & 80.00 & 3200.00 & 35.95 \\ \hline
Standard Deviations  & Empirical & 8.94 & 465.52 & 3.08 \\
 & Theoretical & 8.94 & 465.33 & 3.08 \\ \hline
 & & 1.00 & .7676 & .6686 \\
Correlations    & Empirical  & & 1.00 & .8782 \\
  & & & & 1.00 \\ \hline
  & & 1.00 & .7632 & NA \\
Correlations   & Theoretical  & &1.00 & NA \\
  & & & & 1.00 \\ \hline\hline
      \multicolumn{5}{||c||}{$\tau = 40, \lambda = 4, \nu = 4, \xi = 30$} \\ \hline
&& {$N(\tau)$} & $C_\bullet(\tau)$ & $H(\tau)$ \\ \hline
Means & Empirical & 159.99 & 12793.03 & 13.45 \\
 & Theoretical & 160.00 & 12800.00 & 13.45 \\ \hline
Standard Deviations  & Empirical & 12.67 & 8806.31 & 3.07 \\
 & Theoretical & 12.65 & 8841.84 & 3.08 \\ \hline
 & & 1.00 & .1158 & .2898 \\
Correlations    & Empirical  & & 1.00 & .3910 \\
  & & & & 1.00 \\ \hline
  & & 1.00 & .1144 & NA \\
Correlations   & Theoretical  & &1.00 & NA \\
  & & & & 1.00 \\ \hline\hline
    \end{tabular}
\end{table}

\begin{table}[h]
\centering
    \caption{Coefficient of Determination ($R^2$) associated with the (multiple) linear regression models for $H(\tau)$ versus $N(\tau)$ and $C_\bullet(\tau)$ under the \MODEL\ model. These are based on 100,000 simulation replications of $(N(\tau),C_\bullet(\tau),H(\tau))$ under the four parameter sets.  Note that $\nu = \alpha/\beta$ and $\xi^2 = \alpha/\beta^2$.}
    \label{table: coefficient of determinations}
    \begin{tabular}{||c||c|c|c||} \hline\hline
    & \multicolumn{3}{c||}{Coefficient of Determination ($R^2$)} \\ \hline
    Parameter  & $H(\tau)$ vs & $H(\tau)$ vs  & $H(\tau)$ vs  \\ 
    Set & $N(\tau)$  & $C_\bullet(\tau)$ & $(N(\tau),C_\bullet(\tau))$ \\ \hline
$\tau=20,\lambda=4,\nu=4,\xi=2$ & .4495 & .7712 & .7712 \\ \hline
$\tau=40,\lambda=4,\nu=4,\xi=2$ & .4495 & .7745 & .7747 \\ \hline
$\tau=20,\lambda=4,\nu=4,\xi=30$ & .0857 & .1577 & .2194 \\ \hline
$\tau=40,\lambda=4,\nu=4,\xi=30$ & .0839 & .1558 & .2159 \\ \hline\hline
    \end{tabular}
\end{table}

An interesting mathematical study of the $H$-index was provided in \cite{yong2014critique} using combinatorial theory, where the relationship between the $H$-index and the total citations count of a researcher was examined. It presented a Rule-of-Thumb way to approximate the $H$-index based on the total citations count. It states that for {\em highly-cited} researchers, the $H$-index could be approximated using the square-root of the total citations count according to
\begin{equation}
    \label{Yong approximation}
    H \approx \frac{\sqrt{6} \log(2)}{\pi} \sqrt{C_\bullet(\tau)} \approx .54 \sqrt{C_\bullet(\tau)}.
\end{equation}
The author of \cite{yong2014critique}, Alexander Yong, thus argued that `the $H$-index provides much less independent information than commonly assumed' since it can be closely estimated from total citation counts alone. As a concrete demonstration, we gathered data for 48 faculty members in the Department of Statistics, Department of Mathematics, and Department of Physics and Astronomy at the University of South Carolina in November 2026 pertaining to their total number of citations and their $H$-indices as reported in Google Scholar, though perhaps this data set does not satisfy the {\em highly-cited} criterion overall. This real data set is provided in Appendix B in Table \ref{table-USC data}. Thus the faculty members are from different scholarly fields and their career lengths and their professorial ranks also varied. The first plot in Figure \ref{USC data} provides a scatterplot of the Citation Count ($C$) versus the $H$-index, while the second plot is for the square-root of $C$ versus the $H$-index. In this second plot, we also included the best-fitting no-intercept regression line $\hat{H} =  .48642 \sqrt{C}$. The coefficient of determination was $R^2 = 0.9189$. Observe that the estimate $.48642$ of the slope is close to the $.54$ value in Yong's Rule-of-Thumb.

\begin{figure}[h]
\caption{Citation Counts and $H$-indices of 48 faculty members from three departments at the University of South Carolina gathered from Google Scholar in November 2026.}
\label{USC data}
\centering
\begin{tabular}{cc}
\includegraphics[width=.45\linewidth,height=2in]{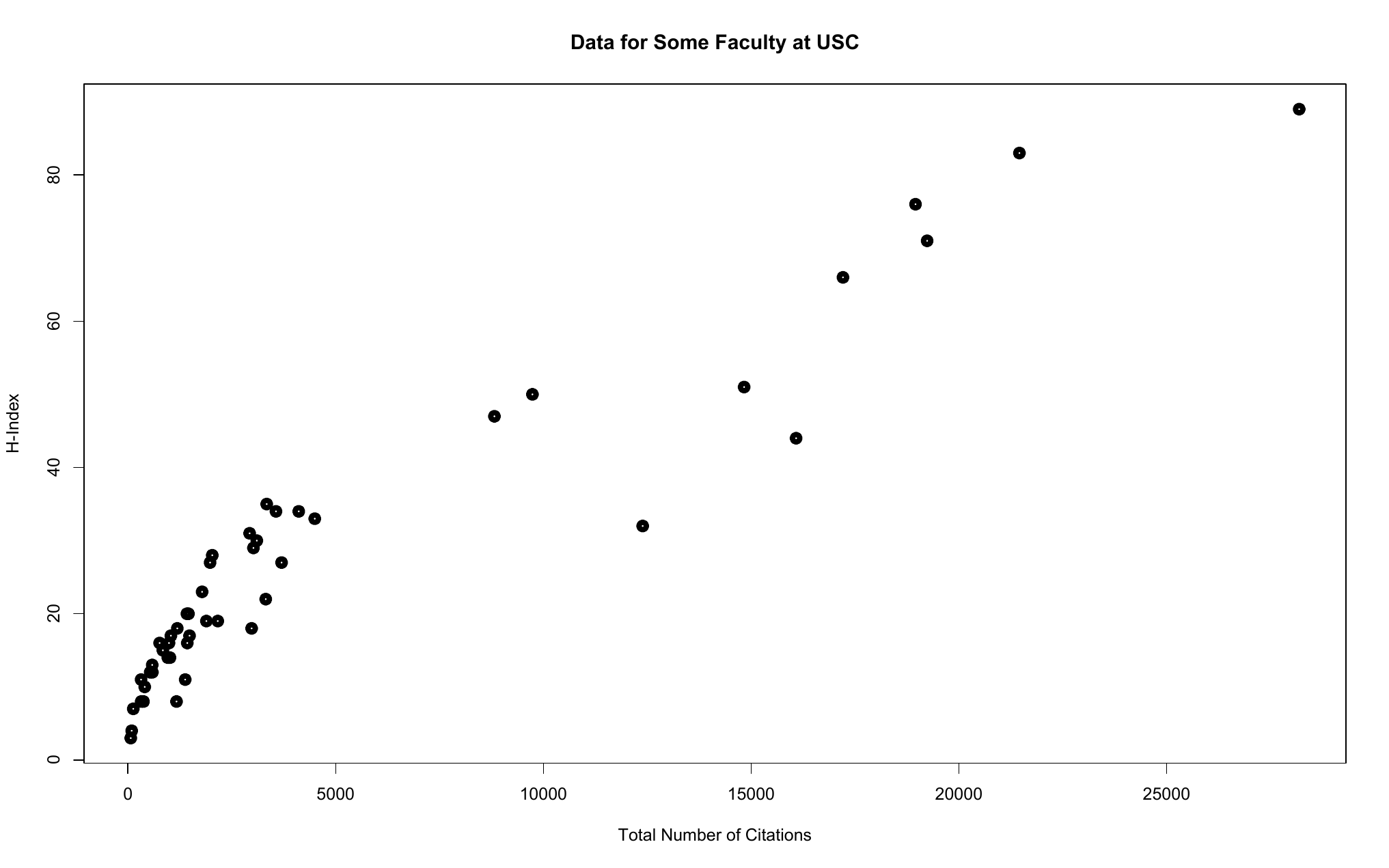} &
\includegraphics[width=.45\linewidth,height=2in]{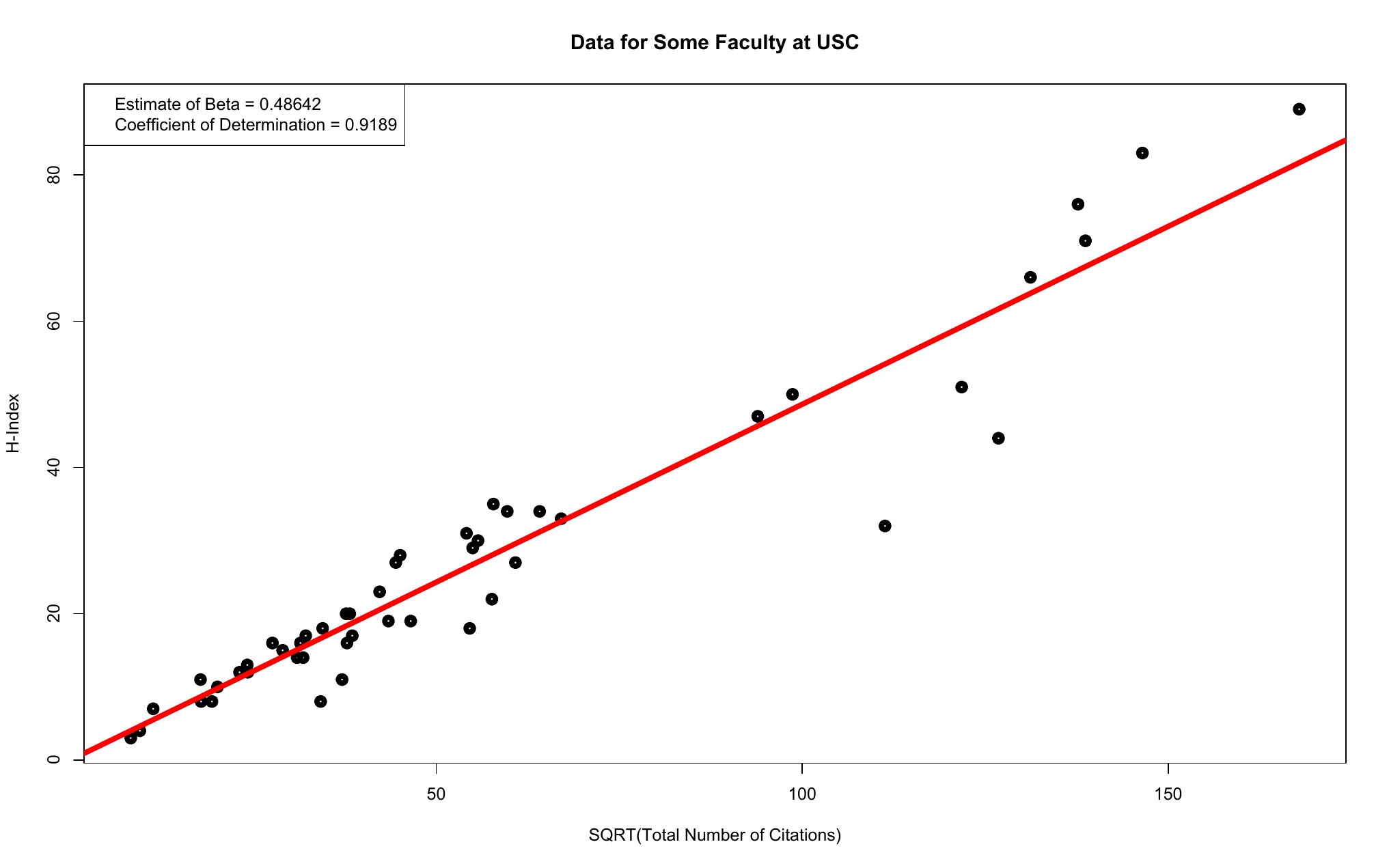}
\end{tabular}
\end{figure}

We further examine this Rule-of-Thumb in light of the \MODEL\ model. For $\tau=20,\lambda=4,\nu=4$ and for each $\xi \in \{1,2,\ldots,35\}$, we generated 100,000 realizations each yielding a value of $H$ and $C_\bullet(\tau)$. We then fitted a regression model with zero-intercept where $H$ is regressed on $\sqrt{C_\bullet(\tau)}$ for these 100,000 pairs. The fitted model provided an estimate of $\hat{\beta}$ of $\beta$ in the model $H = \beta \sqrt{C_\bullet(\tau)} + \epsilon$, as well as an estimate of the coefficient of determination $R^2$, which is the squared correlation between the observed $H$ and the fitted $H$ based on the estimated prediction model $\hat{H}(C_\bullet(\tau)) = \hat{\beta} \sqrt{C_\bullet(\tau)}$. Figure \ref{fig: plot to verify Yong conjecture} presents a plot of these $\hat{\beta}$ and $R^2$ estimates with respect to $\xi$, as well as the plots for the mean $H$-index and the mean total citations. From the plot of $\xi$ versus $\hat{\beta}$, we observe that $\hat{\beta}$ could range in value from about .1 to about .7. The value of $\hat{\beta} \approx .54$ occurs when $\xi \approx 4$ where the mean $H$-value is about 63 and the mean total citation count is about 12,800, so the researcher could be characterized as a highly-cited. However, $\hat{\beta}$ could also be quite small when $\xi$ is large and when the mean $H$-index is low even though the mean total citation count remains at 12,800. As such, at least for the \MODEL\ model, Yong's argument above that the $H$-index provides `less independent information than commonly assumed' may not after all be fully justified. As we had observed already earlier, when $\xi$ is large, the predictive ability of $C_\bullet(\tau)$ or $\sqrt{C_\bullet(\tau)}$ for $H$, as measured by the coefficient of determination, is rather low, in the range of 18\% to 25\%. One may criticize the above study since $\tau$ and $\lambda$ were held fixed. To examine this issue, we also generated data from the \MODEL\ for many researchers, where for each researcher, $\tau$ is generated according to a uniform distribution, while $\lambda$ is generated according to a gamma distribution, and the same conclusion regarding Yong's `less independent information' statement still persists.}


\begin{figure}[h]
    \centering
    \includegraphics[width=\linewidth]{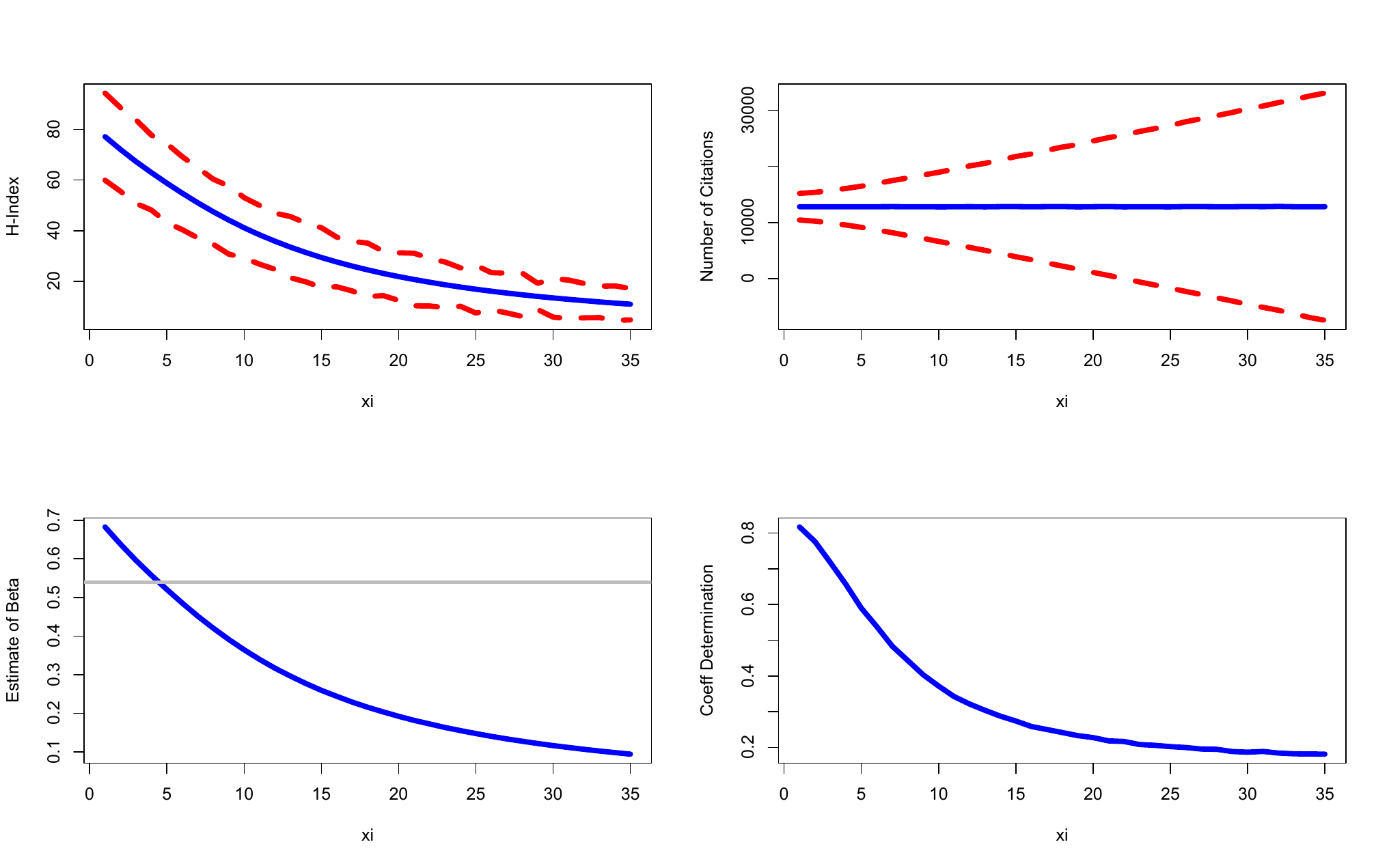}
    \caption{Top left panel plots the mean $H$-index together with the mean plus/minus $(1.96)(SD)$ curves, while the top right panel is for the mean total number of citations. Bottom left panel plots the estimates of $\beta$ in the model $H = \beta \sqrt{C_\bullet(\tau)} + \epsilon$ for different values of $\xi$. The gray horizontal line is at the value of Yong's .54 slope or multiplier. Bottom right panel is a plot  of the coefficient of determinations of the estimated prediction models with respect to $\xi$.  For each value of $\xi$, the results are based on 100,000 replications from the \MODEL\ model with $\tau=20,\lambda=4,\nu=4$.}
    \label{fig: plot to verify Yong conjecture}
\end{figure}


\section{Estimation of Model Parameters}
\label{sec-parameter estimation}

In this section we address the estimation of the model parameters: $(\lambda,\nu,\xi)$, equivalently, $(\lambda,\alpha,\beta)$, given the publication and citation data over a period $[0,\tau]$ of a researcher. We also address the quantification of uncertainty of the resulting estimates. In addition, for purposes of dynamic prediction, we will also estimate the paper-specific citation rates $\eta_{(i)}, i=1,2,\ldots,k$, where $N(\tau) = k$, the number of published papers during the period $[0,\tau]$.

To estimate $\lambda$, we may simply use the `occurrence-exposure rate' estimator
\begin{equation}
\label{estimator of lambda}
\hat{\lambda} = \frac{N(\tau)}{\tau} = \frac{K}{\tau}. 
\end{equation}
This is an unbiased estimator of $\lambda$ and $Var(\hat{\lambda}) = \lambda/\tau$. It is possible, especially when $\tau$ is small, that $K=0$ leading to an estimate of $\hat{\lambda} = 0$, so an alternative option is to use a Bayesian estimator.

Next, suppose that there are $N(\tau) = k$ published papers over $[0,\tau]$, with the successive times of publication being $0 < S_{(1)} < S_{(2)} < \ldots < S_{(k)} \le \tau$. For the $(i)$th publication, let $C_{(i)}$ be the number of citations over $[0,\tau]$, or more precisely over $[S_{(i)},\tau]$. Then an estimator of $\eta_{(i)}$, the citation rate for the $i$th paper is
\begin{equation}
\label{estimator of eta_i}
\hat{\eta}_{(i)} = \frac{C_{(i)}}{\tau - S_{(i)}}, i=1,2,\ldots,k.
\end{equation}
Again, if $C_{(i)} = 0$, then $\hat{\eta}_{(i)} = 0$, so an alternative is to use a Bayesian estimator. Here, we have, for $i=1,2,\ldots,k$,
$$E(\hat{\eta}_{(i)}|\eta_{(i)},S_{()}) = \eta_{(i)} \quad \mbox{and} \quad Var(\hat{\eta}_{(i)}|\eta_{(i)},S_{()}) = \frac{\eta_{(i)}}{\tau - S_{(i)}}.$$
Thus, we note that the estimators $\hat{\eta}_{(i)}, i=1,2,\ldots,k$, have different variabilities or precisions. Consider now estimating the $\nu$ and $\xi$ parameters. We first observe via the iterated rules that
$$E(C_{(i)} | S_{(i)}) = E\{E[C_{(i)}|\eta_{(i)},S_{(i)}] | S_{(i)}\} = E\{(\tau - S_{(i)}) \eta_{(i)}\} = (\tau - S_{(i)}) \nu;$$
\begin{eqnarray*}
Var(C_{(i)} | S_{(i)}) & = & E\{Var[C_{(i)}|\eta_{(i)},S_{(i)}] | S_{(i)}\} + Var\{E[C_{(i)}|\eta_{(i)},S_{(i)}] | S_{(i)}\} \\
& = & (\tau - S_{(i)}) \nu + (\tau - S_{(i)})^2 \xi^2.    
\end{eqnarray*}
Thus,
$$E(\hat{\eta}_{(i)}| S_{()}) = \nu \quad \mbox{and} \quad Var(\hat{\eta}_{(i)}| S_{()}) = \xi^2 + \frac{\nu}{\tau - S_{(i)}}.$$
To estimate $(\nu,\xi^2)$, we could therefore utilize the estimates $\hat{\eta}_{(i)}, i=1,2,\ldots,k$. However, since the $\hat{\eta}_{(i)}$s have different precisions, it will improve the estimation procedure if we use weighted estimators. We recall the following result:

\begin{lemma}
Suppose that $V_1, V_2, \ldots, V_k$ are independent with $E(V_i) = \theta$ and $Var(V_i) = \sigma_i^2$, with $\sigma_i^2$s known. Then a good, with respect to mean-squared error, weighted estimator of $\theta$ is
$$\hat{\theta} = \sum_{i=1}^k w_i V_i \quad \mbox{with} \quad w_i = \frac{(1/\sigma_i^2)}{\sum_{j=1}^k (1/\sigma_j^2)}, i=1,2,\ldots,k.$$
\end{lemma}
We adopt such a weighted estimator. Let us define weights
$$w_{(i)}(\nu,\xi) = \frac{[\xi^2 + \nu/(\tau - S_{(i)})]^{-1}}{\sum_{j=1}^k [\xi^2 + \nu/(\tau - S_{(j)})]^{-1}}, i=1,2,\ldots,k.$$
Set, as initial estimates,
$$\hat{\nu}(0)= \frac{1}{k} \sum_{i=1}^k \hat{\eta}_{(i)} \quad
\mbox{and} \quad
\hat{\xi}^2(0) = \left\{\frac{1}{k} \sum_{i=1}^k [\hat{\eta}_{(i)} - \hat{\nu}(0)]^2\right\} - \left\{\frac{\hat{\nu}(0)}{k} \sum_{i=1}^k \frac{1}{\tau - S_{(i)}}\right\}.$$
We then proceed with an iterative procedure to obtain the estimates of $\nu$ and $\xi^2$ as follows: For $l = 1,2,\ldots$,
\begin{eqnarray*}
& \hat{\nu}(l)  =  \sum_{i=1}^k w_{(i)}(\hat{\nu}(l-1),\hat{\xi}(l-1)) \hat{\eta}_{(i)}; & \\
& \hat{\xi}^2(l)  =  \left\{\sum_{i=1}^k w_{(i)}(\hat{\nu}(l-1),\hat{\xi}(l-1)) [\hat{\eta}_{(i)} - \hat{\nu}(l-1)]^2\right\} - \left\{\frac{\hat{\nu}(l-1)}{k} \sum_{i=1}^k \frac{1}{\tau - S_{(i)}}\right\}. &
\end{eqnarray*}
We iterate this process as $l = 1, 2, \ldots$ until $(\hat{\nu}(l),\hat{\xi}^2(l))$ has converged to $(\hat{\nu},\hat{\xi})$. Thus, the estimation procedure has a `self-consistent' flavor to it, and it leads to a weighted estimator of both $\nu$ and $\xi^2$. We can then  estimate $\alpha$ and $\beta$ via
\begin{equation}\label{eqn:alpha_beta_estim}
    \widehat{\alpha} = (\hat{\nu}/\hat{\xi})^2 \quad \mbox{and} \quad \widehat{\beta} = \hat{\nu}/\hat{\xi}^2.
\end{equation}

\begin{algorithm}[t]
  \caption{Parametric Bootstrap for Uncertainty Quantification in Model Parameter Estimates}
  \label{alg:parametric_bootstrap}
   \scriptsize 
  \begin{algorithmic}[1]
    \State \textbf{Input} $B$, $\tau_{0}$, $\{(s_{(i)}^{(0)}, c_{(i)}^{(0)})\}_{i=1}^{k_{0}}$
    \State \textbf{Output} $\{\widehat{\alpha}^{(b)},\widehat{\beta}^{(b)}, \widehat{\lambda}^{(b)}\}_{b=1}^B$ 
    \State Estimate $\widehat{\alpha}^{(0)},\widehat{\beta}^{(0)}, \widehat{\lambda}^{(0)}$ using observed data $\tau_{0}$, $\{(s_{(i)}^{(0)}, c_{(i)}^{(0)})\}_{i=1}^{k_{0}}$ via estimators in Eqn.~\eqref{estimator of lambda} and Eqn.~\eqref{eqn:alpha_beta_estim}
    \For{$b = 1,...,B$}\Comment{main bootstrap loop} 
    \State Simulate $\{s_{(i)}^{(b)}\}_{i=1}^{k_{b}}$ under the HPP with rate $\widehat{\lambda}^{(0)}$ on $[0, \tau_0)$
    \For{$i = 1,...,k_{b}$}
    \State Simulate $\eta_{(i)}^{(b)}\sim \text{Ga}(\widehat{\alpha}^{(0)},\widehat{\beta}^{(0)})$
    \State Simulate citations $c_{i}^{(b)}\sim \text{Pois}(\eta_{(i)}^{(b)}(\tau_0-s_{(i)}^{(b)}))$
    \EndFor 
    \State Estimate $\widehat{\alpha}^{(b)},\widehat{\beta}^{(b)}, \widehat{\lambda}^{(b)}$ using $\tau_{0}$ and simulated data $\{(s_{(i)}^{(b)}, c_{(i)}^{(b)})\}_{i=1}^{k_{b}}$ via estimators in Eqn.~\eqref{estimator of lambda} and Eqn.~\eqref{eqn:alpha_beta_estim}
    \EndFor 
  \end{algorithmic}
\end{algorithm}

To quantify uncertainty in the model parameter estimates, we adopt a parametric bootstrap procedure, outlined in Algorithm~\ref{alg:parametric_bootstrap}. Our inference procedure was implemented in {\tt R} using custom scripts and applied to the illustrative data given in section \ref{sec-intro}. Table~\ref{tab:param_inference} shows the results for $B=1,000$ bootstrap samples. 

\begin{table}[ht!]
    \caption{Statistical inference for model parameters $\lambda,\alpha,\beta$ from Algorithm~\ref{alg:parametric_bootstrap} on the illustrative data.}
    \label{tab:param_inference}
    \centering
    \begin{tabular}{lccc}
        \toprule
        & $\lambda$ & $\alpha$ & $\beta$ \\
        \midrule
        True Value & 2.00 & 0.25 & 0.25 \\
        \midrule
        Point Estimate & 2.25 & 0.163 & 0.130 \\
        \midrule 
        Bootstrap Mean & 2.24 & 0.242 & 0.238 \\
        \midrule
        2.5\% Bootstrap Quantile & 1.60 & 0.0903 & 0.0598 \\
        50\% Bootstrap Quantile & 2.25 & 0.2206 & 0.1912 \\
        97.5\% Bootstrap Quantile & 2.95 & 0.5040 & 0.6723 \\
        \bottomrule
    \end{tabular}
\end{table}

The citation rates $\eta_{(i)}, i=1,2,\ldots,k$, are not really parameters in the usual sense of a statistical parameter. Initially, each has a gamma distribution with $(\alpha,\beta)$ or $(\nu,\xi)$ parameters. Having observed the data $(k,s_{()},c_{()})$ over $[0,\tau]$, we could update our knowledge of their distribution via Bayes Theorem. This leads to the updated distribution, for $i = 1,2,\ldots,k$, given by
$$\eta_{(i)} | \{(\tau,k,s_{()},c_{()})\} \sim Ga(\alpha+c_{(i)},\beta+(\tau-s_{(i)})).$$
This will become useful in the next section dealing with dynamic prediction. The mean and variance of this updated distribution are, respectively,
$$E[\eta_{(i)}|\{(\tau,k,s_{()},c_{()})\}] = \frac{\alpha + c_{(i)}}{\beta + (\tau - s_{(i)})} = 
\left(\frac{\beta}{\beta + \tau - s_{(i)}}\right) \nu + \left(\frac{\tau - s_{(i)}}{\beta+\tau-s_{(i)}}\right) \hat{\eta}_{(i)};$$
$$Var[\eta_{(i)}|\{(\tau,k,s_{()},c_{()})\}] = \frac{\alpha + c_{(i)}}{[\beta + (\tau - s_{(i)})]^2}.$$
From the above expression, we could actually obtain an empirical Bayes estimates of $\eta_{(i)}$ by replacing $(\alpha,\beta)$ by their estimates. That is,
$$\tilde{\eta}_{(i)} = \frac{\hat{\alpha} + c_{(i)}}{\hat{\beta} + (\tau - s_{(i)})}$$
where $\hat{\alpha} = (\hat{\nu}/\hat{\xi})^2$ and $\hat{\beta} = \hat{\nu}/(\hat{\xi}^2)$. The $\tilde{\eta}_{(i)}$ could serve as a measure of the $i$th paper's ability to be cited, i.e., its {\em citation-health} or {\em citation-proneness}.

In Section \ref{sec-intro} we mentioned that one of the goals of this paper is to provide a way to quantify the uncertainty associated with an observed $H$-index at a given point in time. For the illustrative data, which was for a period $[0,20]$, we found that the observed $H$-index value was 11. A question is how to provide an uncertainty quantification for this observed value using an interval of $H$-index values that are also possible for this researcher at time 20. Two possible approaches for doing so are (i) a theoretical approach and (ii) a Monte Carlo approach.

Since we have estimates $(\hat{\lambda},\hat{\nu},\hat{\xi})$ of the model parameters $(\lambda,\nu,\xi)$, in the theoretical approach we could plug-in these estimates into the formula for the exact distribution of the $H$-index, and then compute the standard deviation of the resulting distribution. This standard deviation could serve as a measure of the degree of precision associated with the observed value. Implementing this for the illustrative data set with $\tau=20$, this standard deviation equals $2.14$, while the mean of the distribution is $9.74$.  One could then assert that the $H$-index value for this researcher at $\tau=20$ could have varied, with approximate 95\% confidence, between $9.74 \pm (1.96)(2.14) = [5.54,13.93]$, an interval that contained the observed value of 11.

In the Monte Carlo approach, we generate $M$ publication and citation data over a time period $[0,\tau]$ according to the model but using the parameter estimates. Each such replication leads to an $H$-value, and so we obtain $M$ $H$-values. We then compute the standard deviation of these values, and also the mean value. We implemented this approach for $\tau=20$ and $M=10,000$. We obtained a standard deviation of $2.14$ and a mean of $9.74$ (by retaining 2 decimal digits). As such, the results of this Monte Carlo approach, which could also be viewed as a parametric bootstrap approach, coincide with the results from the theoretical approach.  For the $10,000$ $H$-values, we also obtained the $2.5\%$ and the $9.75\%$ quantiles, and these turned out to be equal to $6$ and $14$, respectively. The resulting quantile interval $[6,14]$ is similar to the 1.96 standard deviations from the mean interval, that is, the interval $[5.54,13.93]$.  This 95\% quantile interval could be a more robust representation of the uncertainty involved in the observed $H$-index value. 
 
\section{Dynamic Prediction}
\label{sec-dynamic prediction}

\subsection{Simulation Experiment}

Given that we have observed the publication and citation data of a researcher over the period $[0,\tau_0]$, hence also his/her $H$-index at time $\tau_0$, of interest is to predict his/her $H$-index at a later time $\tau_1$. In this section we propose a Monte Carlo or computational approach to obtain an approximate {\em nonparametric} $100(1-\gamma)\%$ prediction interval for the $H$-index at time $\tau_1$.

The idea is to utilize the data over $[0,\tau_0]$ to estimate the model parameters $(\lambda,\nu,\xi)$ or $(\lambda,\alpha,\beta)$ according to the estimation procedure describe in the preceding section. For the published papers over $[0,\tau_0]$, we also obtain the approximate posterior distributions of the $\eta_{(i)}, i=1,2,\ldots,k_0$, where $k_0$ is the number of publications over $[0,\tau_0]$. We then replicate $M$ times the following basic simulation experiment.

For the published papers over $[0,\tau_0]$ which occurred at times $s_{(i)}^{(0)}, i=1,2,\ldots,k_0$, and with observed citation counts $c_{(i)}^{(0)}$, we generate $\eta_{(i)}^{(0)}, i=1,2,\ldots,k_0$, according to the gamma posterior distribution  $Ga(\hat{\alpha}+c_{(i)}^{(0)},\hat{\beta}+(\tau_0-s_{(i)}^{(0)}))$, where $\hat{\alpha}$ and $\hat{\beta}$ are the estimates of $\alpha$ and $\beta$ based on the data over $[0,\tau_0]$. Using these generated $\eta_{(i)}^{(0)}$, we obtain the additional citation counts $d_{(i)}^{(0)}$ for each of these published papers that will arise over the time period $(\tau_0,\tau_1]$ according to a Poisson distribution with rate $\eta_{(i)}^{(0)} (\tau_1-\tau_0)$. At time $\tau_1$, the total citation count for the $i$th publication in $[0,\tau_0]$ will be $c_{(i)}^{(0)} + d_{(i)}^{(0)}$.

Over the time period $(\tau_,\tau_1]$, we generate publication times $\tau_0 < s_{(1)}^{(1)} < s_{(2)}^{(1)} < \ldots < s_{(k_1)}^{(1)} \le \tau_1$ according to a homogeneous Poisson process with rate $\hat{\lambda}$. As such, $k_1$ is the realization of a Poisson random variable with rate $\hat{\lambda}(\tau_1-\tau_0)$.
For each $j=1,2,\ldots,k_1$, we  generate $\eta_{(j)}^{(1)}$ according to a $Ga(\hat{\alpha},\hat{\beta})$ distribution, then a citation count $d_{(j)}^{(1)}$  according to a Poisson distribution with rate $\eta_{(j)}^{(1)} (\tau_1 - s_{(j)}^{(1)})$. 

For this simulation replication, we therefore have $k = k_0 + k_1$ published papers over $[0,\tau_1]$ which occurred at $((s_{(i)}^{(0)}, i=1,\ldots,k_0),(s_{(j)}^{(1)}, j=1,\ldots,k_1))$, and with citation counts $((c_{(i)}^{(0)} + d_{(i)}^{(0)}, i=1,\ldots,k_0),(d_{(j)}^{(1)},j=1,\ldots,k_1))$. The value of the $H$-index at time $\tau_1$ could then be computed from this aggregate data. This procedure is summarized in Algorithm~\ref{alg:predictive_conf_bands}. 

However, Algorithm~\ref{alg:predictive_conf_bands} does not fully account for the variabilities in the estimated model parameters $(\widehat{\lambda},\widehat{\alpha},\widehat{\beta})$ used to condition the simulation. These variabilities will propagate in the predictive distribution $H(\tau_1)$ when the fixed parameter estimates are replaced by their bootstrapped counterparts as in Algorithm~\ref{alg:parametric_bootstrap}. To account for these additional variabilities, we have an {\em augmented} approach which is implemented in Algorithm~\ref{alg:bootstrapped_predictive_conf_bands}. 

Across the $M$ simulation replications from either Algorithms~\ref{alg:predictive_conf_bands} or \ref{alg:bootstrapped_predictive_conf_bands}, we obtain $M$ values of the $H$-index at time $\tau_1$, denoted by $\{h_m, m=1,2,\ldots,M\}$. Based on these $M$ realizations, a realization of $M$ independent random variables whose common distribution is an estimate of the true distribution of the $H$-index, we could obtain a point prediction and a prediction interval of the $H$-index at time $\tau_1$. But, we first digress to present a discussion of the problem of {\em nonparametrically} predicting the value of a discrete random variable based on a random sample.

\begin{algorithm}[t]
  \caption{Approximate Prediction Distribution for Future $H$-Index}
  \label{alg:predictive_conf_bands}
   \scriptsize 
  \begin{algorithmic}[1]
    \State \textbf{Input} $B$, $\tau_{0}$, $\tau_{1}$, $\{(s_{(i)}^{(0)}, c_{(i)}^{(0)})\}_{i=1}^{k_{0}}$
    \State \textbf{Output} $\{h_m\}_{m=1}^M$
    \State Estimate $\widehat{\alpha},\widehat{\beta}, \widehat{\lambda}$ using estimators from Section~\ref{sec-parameter estimation}
    \For{$m = 1,...,M$}
    \For{$i = 1,...,k_{0}$}\Comment{Simulate new citations for observed publications} 
    \State Simulate from posterior $\eta_{(i)}^{(0)}\sim \text{Ga}(\widehat{\alpha} +  c_{(i)}^{(0)},\widehat{\beta} + (\tau_0 -  s_{(i)}^{(0)}))$
    \State Simulate additional citations $d_{i}^{(0)}\sim \text{Pois}(\eta_{(i)}^{(0)}(\tau_1-\tau_0))$
    \EndFor 
    \State Simulate $\{s_{(j)}^{(1)}\}_{j=1}^{k_{1}}$ under the HPP with rate $\widehat{\lambda}$ on $(\tau_0, \tau_1]$\Comment{Simulate number and times of future publications over $(\tau_0,\tau_1]$} 
    \For{$j = 1,...,k_{1}$}\Comment{Simulate citation counts for future publications} 
    \State Simulate $\eta_{(j)}^{(1)}\sim \text{Ga}(\widehat{\alpha},\widehat{\beta})$
    \State Simulate $d_{(j)}^{(1)}\sim \text{Pois}(\eta_{(j)}^{(1)}(\tau_1-s_{(j)}^{(1)}))$
    \EndFor 
    \State Calculate $H$-index $h_{m}$ using $\{s_{(i)}^{(0)}\}_{i=1}^{k_{0}},\{s_{(j)}^{(1)}\}_{j=1}^{k_{m}}$  and $\{c_{(i)}^{(0)}+d_{(i)}^{(1)}\}_{i=1}^{k_{0}},\{d_{(j)}^{(1)}\}_{j=1}^{k_{1}}$
    \EndFor
  \end{algorithmic}
\end{algorithm}

\begin{algorithm}[t]
  \caption{Bootstrapped Approximate Prediction Distribution for Future $H$-Index}
  \label{alg:bootstrapped_predictive_conf_bands}
   \scriptsize 
  \begin{algorithmic}[1]
    \State \textbf{Input} $M$, $\tau_{0}$, $\tau_{1}$, $\{(s_{(i)}^{(0)}, c_{(i)}^{(0)})\}_{i=1}^{k_{0}}$
    \State \textbf{Output} $\{h_m\}_{m=1}^M$
    \State Get $\{\widehat{\alpha}^{(m)},\widehat{\beta}^{(m)}, \widehat{\lambda}^{(m)}\}_{m=1}^M$ via Algorithm~\ref{alg:parametric_bootstrap} with $M$, $\tau_{0}$, $\tau_{1}$, $\{(s_{(i)}^{(0)}, c_{(i)}^{(0)})\}_{i=1}^{k_{0}}$ 
    \For{$m = 1,...,M$}
    \For{$i = 1,...,k_{0}$}\Comment{Simulate new citations for observed publications} 
    \State Simulate from posterior $\eta_{(i)}^{(m)}\sim \text{Ga}(\widehat{\alpha}^{(m)} +  c_{(i)}^{(0)},\widehat{\beta}^{(m)} + (\tau_0 -  s_{(i)}^{(0)}))$
    \State Simulate additional citations $d_{i}^{(m)}\sim \text{Pois}(\eta_{(i)}^{(m)}(\tau_1-\tau_0))$
    \EndFor 
    \State Simulate $\{s_{(j)}^{(m)}\}_{j=1}^{k_{m}}$ under the HPP with rate $\widehat{\lambda}^{(m)}$ on $(\tau_0, \tau_1]$\Comment{Simulate number and times of future publications over $(\tau_0,\tau_1]$} 
    \For{$j = 1,...,k_{m}$}\Comment{Simulate citation counts for future publications} 
    \State Simulate $\eta_{(j)}^{(m)}\sim \text{Ga}(\widehat{\alpha}^{(m)},\widehat{\beta}^{(m)})$
    \State Simulate $d_{(j)}^{(m)}\sim \text{Pois}(\eta_{(j)}^{(m)}(\tau_1-s_{(j)}^{(m)}))$
    \EndFor 
    \State Calculate $H$-index $h_{m}$ using $\{s_{(i)}^{(0)}\}_{i=1}^{k_{0}},\{s_{(j)}^{(m)}\}_{j=1}^{k_{m}}$  and $\{c_{(i)}^{(0)}+d_{(i)}^{(m)}\}_{i=1}^{k_{0}},\{d_{(j)}^{(m)}\}_{j=1}^{k_{m}}$
    \EndFor
  \end{algorithmic}
\end{algorithm}

\subsection{Constructing Nonparametric Prediction Intervals}

Let $X_0$ be a discrete random variable with distribution function (DF) $F(x) = \Pr\{X_0 \le x\}$ and with jump points $\mathfrak{X} = \{a_l, l=1,2,\ldots\}$. Define the associated quantile function (QF) via, for $p \in (0,1)$,
$$Q(p) = F^{-1}(p) = \inf\{x \in \Re:\ F(x) \ge p\} = \min\{a \in \mathfrak{X}: F(a) \ge p\}.$$
Then, for every $p \in (0,1)$, $Q(p) \in \mathfrak{X}$, that is, $Q(p)$ is one of the jump points of $F$. Also, note that the mapping $p \mapsto Q(p)$ is right-continuous with left-hand limits and is non-decreasing. In addition, we have $F[Q(p)] \ge p$ and $F[Q(p)-] < p$ for every $p \in (0,1)$. If $F$ is known, hence $Q$ is also known,  then a possible predictor of $X_0$ is the median $Q(1/2)$, or if it exists, the mean $\mu = \sum_{l=1}^\infty a_l [F(a_l) - F(a_l-)]$. Given a $\gamma \in (0,1)$, a possible nonparametric $100(1-\gamma)\%$ prediction interval for $X_0$ is given by $I(\gamma) = [Q(\gamma/2),Q(1-\gamma/2)],$ since
$$\Pr_F\{X_0 \in I(\gamma) \} = F[Q(1-\gamma/2)] - F[Q(\gamma/2)-] \ge (1 - \gamma/2) - \gamma/2 = 1 - \gamma.$$
As such this could be a {\em conservative} $100(1-\gamma)\%$ prediction interval for $X_0$. If one desires a prediction interval with an {\em exact} confidence level, then a {\em randomized} prediction interval will be needed; however, we do not pursue this approach in this paper.

The distribution $F$, hence $Q$, is usually unknown. Thus, a random sample $X_1, X_2, \ldots, X_n$, which are IID from $F$, is observed. The goal then is to use this sample data to obtain a predictor of an unobserved $X_0$, and to construct a $100(1-\gamma)\%$ prediction interval for $X_0$, which is a random interval determined by $\gamma$ and $X_1, X_2, \ldots, X_n$, denoted by $\hat{I}(\gamma;X_1,X_2,\ldots,X_n)$, such that whatever $F$ is,
$$\Pr_F\{X_0 \in \hat{I}(\gamma;X_1,X_2,\ldots,X_n)\} \ge 1 - \gamma.$$
Let the empirical distribution function (EDF) associated with $X_1,X_2,\ldots,X_n$ be denoted by
$$\hat{F}_n(x) = \hat{F}_n(x;X_1,X_2,\ldots,X_n) = \frac{1}{n} \sum_{i=1}^n I\{X_i \le x\}.$$
The associated empirical quantile function (EQF) is
$$\hat{Q}_n(p) = \hat{Q}_n(p;X_1,X_2,\ldots,X_n) = \hat{F}_n^{-1}(p;X_1,X_2,\ldots,X_n) = \inf\{x \in \Re: \hat{F}_n(x) \ge p\}.$$
A predictor of $X_0$, based on the sample $X_1,X_2,\ldots,X_n$, is then the sample median
$$\hat{X}_0 = \hat{Q}_n(1/2;X_1,X_2,\ldots,X_n),$$ or one may use the sample mean $\bar{X} = \frac{1}{n} \sum_{i=1}^n X_i$.
An approximate nonparametric $100(1-\gamma)\%$ prediction interval for $X_0$ is
$$\hat{I}_n(\gamma;X_1,X_2,\ldots,X_n) = [\hat{Q}_n(\gamma/2;X_1,X_2,\ldots,X_n), \hat{Q}_n(1 - \gamma/2;X_1,X_2,\ldots,X_n)].$$
This is an asymptotically valid prediction interval for $X_0$ because of the convergence in probability of $\hat{F}_n(x)$ to $F(x)$ and $\hat{Q}_n(p)$ to $Q(p)$ as $n \rightarrow \infty$; that is, as $n \rightarrow \infty$,
$\hat{F}_n(x) \stackrel{pr}{\rightarrow} F(x)$ and $\hat{Q}_n(p) \stackrel{pr}{\rightarrow} Q(p),$
which guarantee that
$$\lim_{n\rightarrow\infty} \Pr_F\{X_0 \in \hat{I}_n(\gamma;X_1,X_2,\ldots,X_n)\} \ge 1 - \gamma.$$

\subsection{Prediction Interval for the $H$-Index}

We now apply the above theory to predict the $H$-index at time $\tau_1$. For the $M$ simulated $H$-index values $\{h_m, m=1,\ldots,M\}$, let $\hat{F}_M$ and $\hat{Q}_M$ be the associated EDF and EQF, respectively, that is,
$$\hat{F}_M(h) = \frac{1}{M} \sum_{m=1} ^M I\{h_m \le h\} \quad \mbox{and} \quad \hat{Q}_M(p) = \inf\{h: \hat{F}_M(h) \ge p\}.$$
At this point we note that the $\{h_m, m=1,2,\ldots,M\}$ is not a realization of a random sample from the {\em true} distribution of $H(\tau_1)$, but is rather a realization of a random sample from an {\em estimate} of this true distribution, since we are utilizing estimated model parameters instead of the true model parameters, with such estimates of the model parameters obtained from the observed publication and citation data over the time period $[0,\tau_0]$. As such, there will be an additional variability arising from the use of these parameter estimates, aside from the variability arising from the Monte Carlo experiment. With $M$ large, we are able to control the latter variability, but the former variability will depend on how large the observed publication and citation data were over $[0,\tau_0]$. With this caveat, a possible predictor of $H(\tau_1)$ will be $\hat{H}(\tau_1) = \hat{Q}_M(1/2)$ or the sample mean $\bar{h}_M = \frac{1}{M} \sum_{m=1}^M h_m$, while a possible approximate nonparametric $100(1-\gamma)\%$ prediction interval for $H(\tau_1)$ is
$$\hat{I}_M(\gamma;h_m, m=1,\ldots,M) = [\hat{Q}_M(\gamma/2), \hat{Q}_M(1-\gamma/2)].$$
%

%
%

\begin{figure}
\caption{Histogram of the predicted $H$-index values at $\tau_1=30$ for the illustrative data set based on $M=10000$ simulation replications, which was based on publication and citation data on $[0,\tau_0 = 20]$.}
\label{fig-histogram predictions}
\begin{center}
\includegraphics[width=0.85\textwidth]{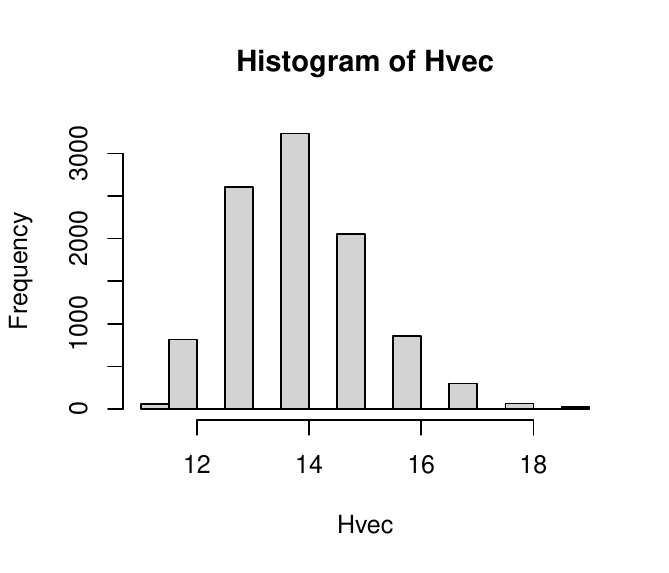}
\end{center}
\end{figure}

We implemented this procedure using {\tt R} programs we developed. For the illustrative data set, we had $\tau_0=20$ and the observed $H$-index at $\tau_0$ was $H_0 = 11$. Suppose that we wanted to predict the $H$-index at time $\tau_1 = 30$. Figure \ref{fig-histogram predictions} presents the histogram of the predicted $H$-index values at $\tau_1=30$ with $M=10000$ simulation replications of Algorithm~\ref{alg:predictive_conf_bands}. Using the {\tt mean} and {\tt quantile} functions in {\tt R}, the mean and median are, respectively, $14.06$ and $14$; the standard deviation was $1.26$. The approximate 95\% nonparametric prediction interval is $\hat{I}(.05) = [12,17]$. The observed exact percentage of the simulated 10000 $H$-index values falling in the interval $[12,17]$ was 98.59\%. As such, given the illustrative data set over the time $[0,20]$ with $H = 11$ at $\tau_0=20$, we would then predict that at time $\tau_1=30$ (that is, 10 years later), the $H$-index will be between 12 and 17, inclusive, with confidence of at least 95\%.

\begin{figure}[!ht]
\caption{Predicted median, mean, and the 95\% point-wise nonparametric prediction band of the $H$-index for $\tau_1 \in (20,40]$ given the illustrative data up to $\tau_0 = 20$. Resuls are shown for both Algorithm~\ref{alg:predictive_conf_bands} (left) and Algorithm~\ref{alg:bootstrapped_predictive_conf_bands} (right), with $M=1,000$ simulation replications at each time point.}
\label{fig-prediction band}
    \begin{minipage}{0.49\textwidth}
        \centering
        \includegraphics[width=\textwidth]{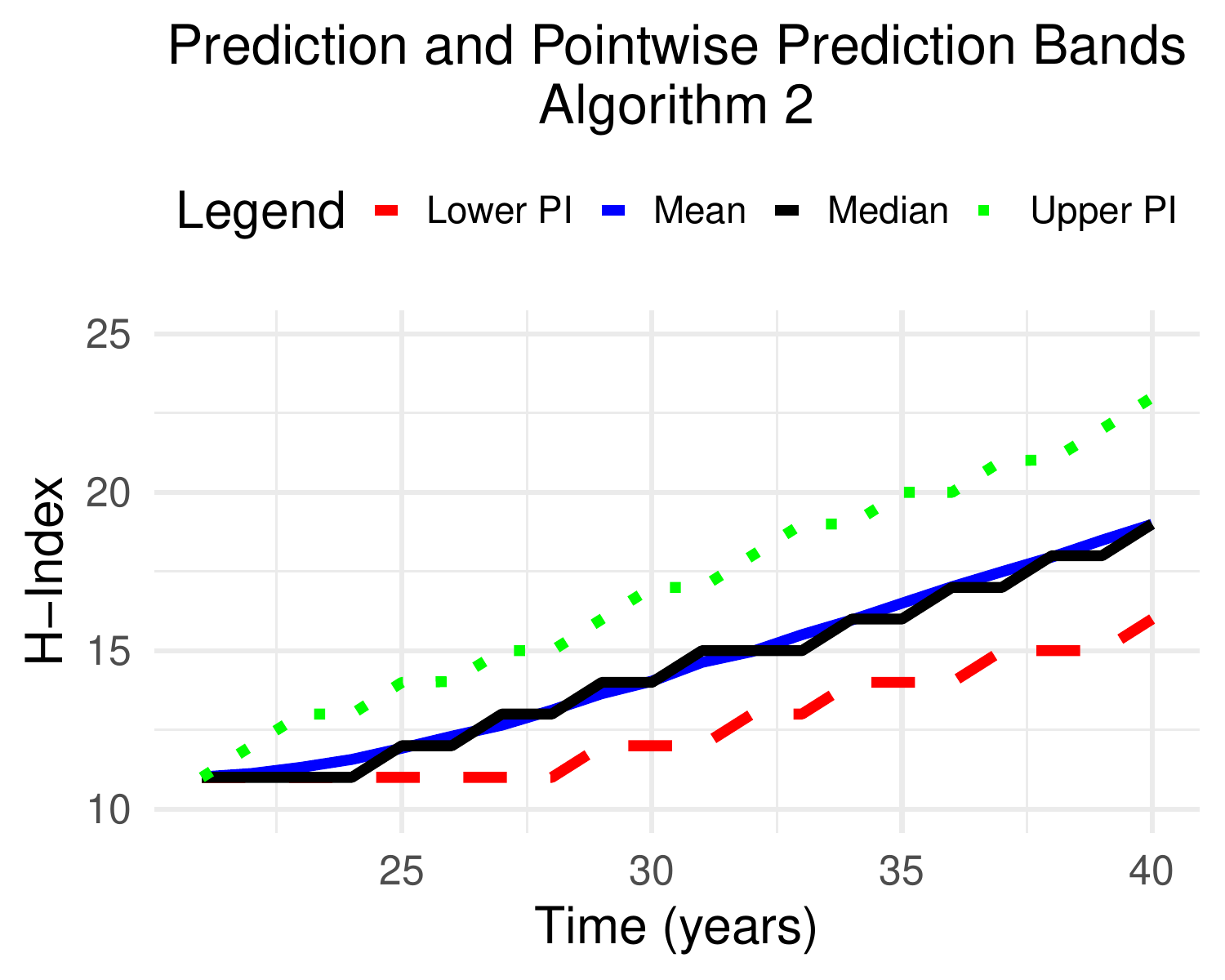}
    \end{minipage}
    \hfill
    \begin{minipage}{0.49\textwidth}
        \centering
        \includegraphics[width=\textwidth]{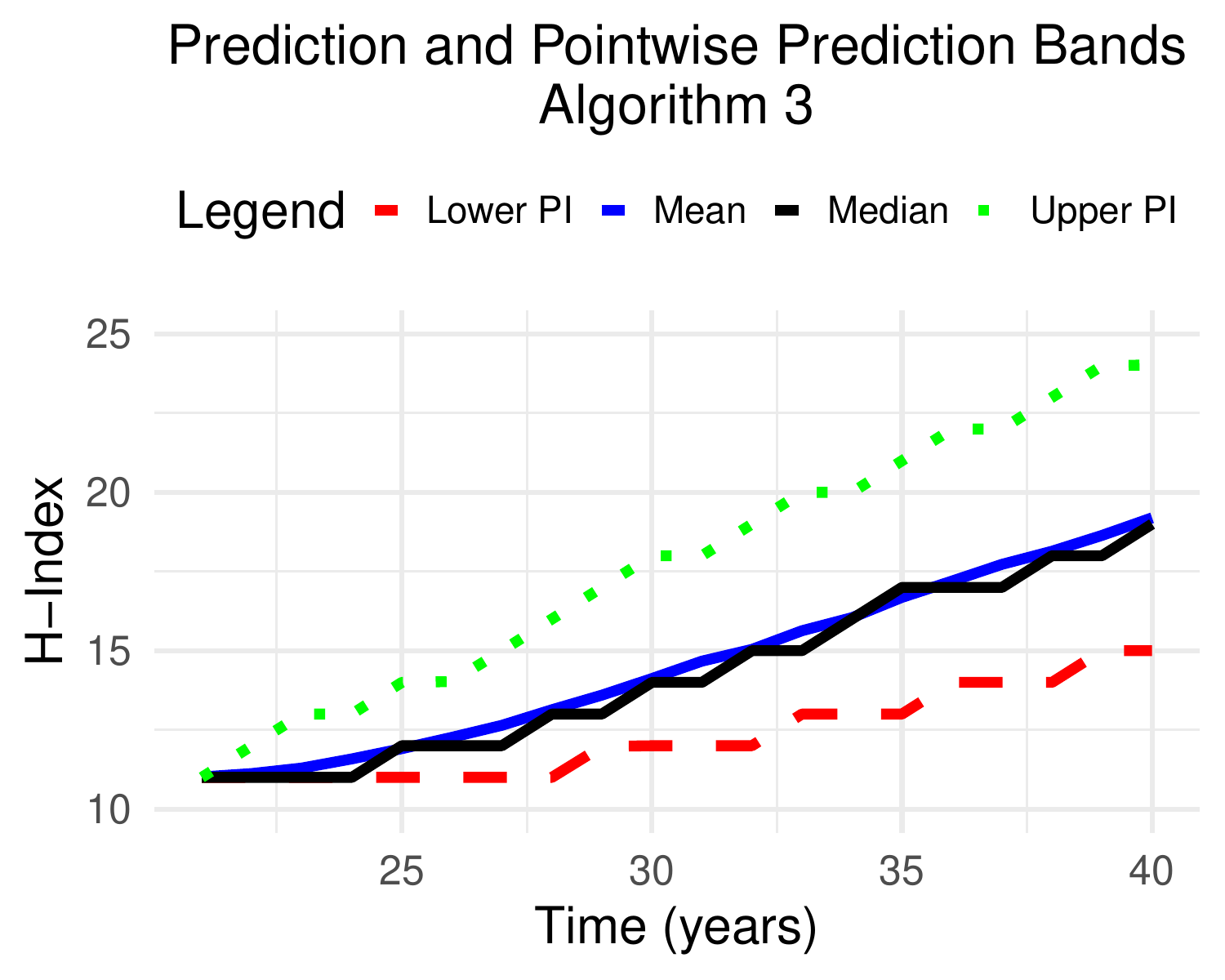}
    \end{minipage}
\end{figure}

Figure \ref{fig-prediction band} shows point-wise estimates and 95\% nonparametric prediction bands for the $H$-index up to $20$ years in the future, conditioned on the data up to time $\tau_0 = 20$ years. Results are shown for simulations from both  Algorithm~\ref{alg:predictive_conf_bands} and Algorithm~\ref{alg:bootstrapped_predictive_conf_bands}. We see that the point predictions (mean and median) are similar between the two approaches, while the prediction bands from Algorithm~\ref{alg:bootstrapped_predictive_conf_bands} are consistently wider. This result is expected, as the latter approach accounts for the additional variability induced by the estimation of the model parameters when approximating the predictive distribution of $H(\tau_1)$. To be on the conservative side, we recommend the use of the prediction interval arising from Algorithm~3. 

%

Of course, the inferential methodologies are based on \MODEL\ model, so caution must be exercised since as discussed previously, this model may not reflect reality well. 

\section{Limitations of Model and Data Gathering}
\label{sec-limitations}

We mentioned in Section \ref{sec-intro} that the stochastic model assumed is an idealized and not a realistic one, but that it enables the study of probabilistic properties of the $H$-index. In this section we discuss some limitations of this model, as well as constraints in gathering the publication and citation data for each researcher. We also discuss other limitations inherent when dealing with publication and citation research.

The assumed rate homogeneity in the publication and citation processes is clearly unrealistic, since as mentioned in several papers, citations on a paper may possess the property of the ``rich getting richer''. In addition, over the course of a researcher's career, the rate of publication will also vary over time. More junior researchers, at least those in academic positions, will have higher intensities of publishing papers because of the demands on their job to get tenured and promoted, whereas more senior researchers will enter into other roles, such as administrative roles, which could negatively impact their publication rates. Other researchers may retire and lessen their research activities, and this could further impact their publication rates. Of course, it is also possible, especially in the physical, biological, chemical, engineering, and medical sciences, that senior researchers will be co-authors, usually as senior authors, in papers that emanate from their research laboratories or groups. More realism in the modeling of the publication process could come about by considering dynamic hazard-based models that have been used in the medical, health, and engineering sciences, such as those studied in \cite{Pena2006,PenSlaGon2007}.


Regarding the citation process, there will usually be a lag when a just-published paper starts getting cited, though this is now somewhat lessened with the advent of preprints being available in sites such as the Math arXiv \cite{MathArXiV} or BioR$\chi$iv \cite{bioRXiv}. Furthermore, when a paper starts getting cited, it is possible that the rate of citations could increase as other researchers get into the research topic of this published paper, the Matthew effect or the ``rich gets richer'' phenomenon mentioned earlier. Again, a dynamic hazard-based model may be a more appropriate model for this citation process.

Both the publication date and the citations dates of a paper may simply appear as panel data (cf., \cite{WangWangLinWang2024}), that is, we only know that the publication time or the citation time belong to a certain interval, instead of being an {\em exact} time. \RED{Indeed, this is the case for several publicly accessible citation databases \cite{tang2008arnetminer}.} Of course, the publication dates of journals are exact date, but since journals are published usually on a quarterly basis, then these publication dates, hence also their citation dates, are of the panel-type data. The $H$-index by itself is not affected by the dates of publication and citations; however, if one wants to obtain the distribution of the $H$-index over a specified period, as well as when one wants to predict the $H$-index in the future for a researcher, then these exact publication and citation dates become critical. It will therefore be of interest to study its distributional properties when {\em only} panel-type data, instead of exact times, are available. 

To see the impact of having panel data for the model with the assumed homogeneous Poisson processes for the publication and citation processes, consider the estimation of $\lambda$ associated with the publication process. Suppose that we only know $K_g, g=1,2,\ldots,G+1$, where $K_g$ is the number of published papers in $(T_{(g)},T_{(g-1)}]$, where $0 = T_{(0)} < T_{(1)} < \ldots < T_{(G)} < T_{(G+1)} = \tau$, which forms the intervals leading to the panel data. Since $K_g, g=1,2,\ldots,G+1,$ are independent due to the independent increments property of HPPs, and since $K_g \sim POI(\lambda(T_{(g)} - T_{(g-1)}))$, the likelihood function for $\lambda$ is given by
$$L(\lambda) = \prod_{g=1}^{G+1} \frac{\exp\{-\lambda(T_{(g)} - T_{(g-1)})\} [\lambda(T_{(g)} - T_{(g-1)})\}]^{k_g}}{k_g!} \propto \lambda^k \exp(-\lambda \tau)$$
where $k = \sum_{g=1}^{G+1} k_g$ and since $\tau = \sum_{g=1}^{G+1} [T_{(g)} - T_{(g-1)}]$. As a consequence, the maximum likelihood estimate of $\tau$ based on the panel data is also
$\hat{\lambda} = {k}/{\tau}$, which is the same as the estimate obtained when we have the exact publication times. 
However, consider estimating the citation rates $\eta_{(i)}$s for the $k$ papers. We do not know the exact times $S_{(i)}$s of when these papers where published, so for the $i$th paper we will not know the exact period $(\tau - S_{(i)},\tau]$ in which citations to this paper may occur. One may use for $S_{(i)}$ the upper endpoint of the interval  in which the paper was published, with this upper endpoint usually corresponding to the date of the publication of the journal issue, but this approach may lead to biases or overestimation of the $\eta_{(i)}$s. Thus, with panel data, there are more complications when estimating the $\eta_{(i)}$s. This situation with panel data therefore requires closer and further study.

\section{Concluding Remarks}
\label{sec-concluding remarks}

In this paper we considered the \MODEL\ model based on homogeneous Poisson processes for both the publication and citation accrual of a researcher, a model that was also considered in \cite{Burrell2007}. Through this model we were able to derive the exact distribution of the $H$-index, the current foremost single-number measure or index of a researcher's productivity and impact. We admit that the \MODEL\ stochastic model is idealized and most likely not realistic considering that the research-productive lifetime of a researcher will generally be at least 30 years and so many factors could affect the publication rate of a researcher over the period of his/her professional career. Changing research foci among many research groups will also lead to the citation rate of a paper to change over time. Nevertheless, reflecting Box's `all models are wrong but some are useful' aphorism, the model enables the analysis of the properties of the $H$-index when the researcher's horizon changes, or when the variability of the citation processes of different papers changes. In particular, with the same rate of citation but varying variability, the $H$-index decreases when the citation variability increases. \RED{Furthermore, it allowed us to examine and expose limitations of a Rule-of-Thumb proposed in \cite{yong2014critique} for determining the $H$-index based on total citation count of a researcher.} The model also allowed the dynamic prediction of the $H$-index in a future time based on a nonparametric prediction interval, using a Monte Carlo approach but informed by the publication and citation data on or before a given time.

It should be mentioned that the \MODEL\ model could have applicability in other settings, such as actuarial, medical, or engineering settings, and not necessarily pertaining to just $H$-indices. For instance, in insurance settings, the publication times may correspond to approval of new policies, while the citation times may correspond to claims for a given policy. The model may also be used to compare the research productivity of groups of researchers, with the comparison facilitated by estimating the model parameters which could vary over the different groups. This will entail the consideration of publication and citation data for a sample of researchers from each of the research groups. The population model induced by \MODEL\ model alluded to in the last portion of Section \ref{sec-stochastic model}, where $\tau$ and $\lambda$ are also assigned their distributions, will be useful in this context. 

However, with the noted deficiencies of the \MODEL\ model, more realistic dynamic models for the publication and citation processes will need to be considered in future research, \RED{including models that incorporate covariates, such as the researcher's scholarly area, geographical location, institutional affiliation, gender, age, etc., and possibly the paper's topics. For example, the citation process for the $(i)$th paper may satisfy the property
\begin{eqnarray*}
& \Pr\{dC_{(i)}(t) = 1 | (C_{(i)}(v), v \in [S_{(i)},t)), \mathbf{X}_{(i)}, \eta_{(i)}, S_{(i)}\} \approx & \\ & \eta_{(i)} \rho_{(i)}[C_{(i)}(t-)] \exp\{\mathbf{X}_{(i)} \mathbf{\beta}_{(i)}\} dt, \quad \mbox{for $t \ge S_{(i)}$}, &
\end{eqnarray*}
where $\rho(\cdot)$ is a positive non-decreasing function (e.g., $\rho(c) = \theta^{ \log(1+c)}$ for $\theta \ge 1$), $\mathbf{X}_{(i)}$ is a vector of covariates associated with the researcher and the $(i)$th paper. This is a type of dynamic model for recurrent events (note that citing a paper is a recurrent event) considered in \cite{PenSlaGon2007}, and the $\rho(\cdot)$ function component models the `rich gets richer' citation property of a paper.}

Aside from the model limitations, one could also be limited with the type of data that could be available. More realistically, the publication and citation data will be of a panel-type form, and if this is the case, the estimation and prediction procedures will also need to be modified. 

\section*{On Artificial Intelligence (AI) Use}
The authors use of AI in this research work was limited to literature searches. All the mathematical and theoretical results were developed and derived by the authors without the use of AI.

\section*{Funding Declaration}
\label{sec-Funding}
The research was not supported by any funding agency or research grant.

\section*{Declaration of Author Contributions}
\label{sec-Author Contributions}

E.P.\ conceived of the research project and ideas, proposed the model, derived the theoretical results, developed some of the algorithms, wrote some of the computer codes, designed the numerical and simulation studies, gathered the real data set, and drafted the manuscript.
W.C.\ verified the theoretical results, developed some of the algorithms, wrote some of the computer codes, performed numerical and simulation studies, explored potential real data sets, and contributed in drafting the manuscript. 
Both E.P.\ and W.C.\ then finalized the manuscript.

\section*{Acknowledgements}
\label{sec-Acknowledgements}

The authors thank the reviewers, associate editor and editor for their useful comments and critiques, and for alerting us to many other works dealing with the $H$-index. We also thank Professor Taeho Kim of Lehigh University for his careful reading of an earlier version of the manuscript.

\bibliographystyle{plainurl}
\bibliography{H_Index.bib}

\newpage

\begin{appendices}

\section{The Illustrative Data Set}
\label{sec_app - illustrative data}

\begin{table}[h]
\caption{The illustrative data set consisting of the publication number ({\tt Pub\#}), publication time ({\tt PubTime}, $s$), and number of citations ({\tt Citations}) over the period $[0,20]$. This data set was generated according to the HPP-based stochastic model with parameter values $\tau = 20$, $\lambda=2$, $\nu=1$, $\xi=2$, $\alpha=0.25$, and $\beta=.25$.}
\label{table-illustrative data}
\begin{center}
\begin{tabular}{ccc| ccc} \hline\hline
 {\tt Pub\#}  &    {\tt PubTime} ($s$) & {\tt Citations} & {\tt Pub\#}  &    {\tt PubTime} ($s$) & {\tt Citations} \\ \hline\hline
       1 & 1.083  &      29 &       24  &9.892 &        0\\
      2  & 1.131   &      7 &        25  &9.962  &       0\\
       3  &1.692   &      0 &       26 &10.560  &       0\\
       4  &2.613  &      71 &        27 &10.887  &     169\\
         5  &3.024 &       28 &        28 &11.143  &       3\\
         6  &3.925  &       0 &        29 &11.715  &       0\\
        7  &4.330   &      0 &        30 &11.813  &       0\\
         8  &4.339   &     21 &        31 &12.249  &       0\\
         9  &4.867 &       86 &        32 &12.341 &       43\\
      10  &5.346   &      7 &        33 &12.375   &     15\\
       11  &5.390   &      0 &       34 &12.597   &      0\\
       12  &6.023  &       0 &        35 &12.652 &       21\\
      13  &6.201   &      4 &        36 &12.664  &       0\\
       14  &6.234   &      0 &        37 &12.785  &       0\\
       15  &6.263   &    101 &        38 &14.858   &      0\\
       16  &6.311   &      3 &        39 &14.893  &       4\\
       17  &6.368  &       0 &        40 &15.165  &       1\\
       18  &7.009 &        0 &        41 &15.358 &        0\\
       19  &7.835   &      0 &        42 &15.633 &        0\\
       20  &8.107  &       0 &        43 &16.980  &       0\\
       21  &8.171   &      0 &       44 &17.580  &       0\\
       22  &8.728   &      3 &        45 &18.693   &      1\\
       23 & 9.100    &    15 & & & \\ \hline\hline
\end{tabular}
\end{center}
\end{table}

\newpage

\section{Citation and $H$-Index Data for Some USC Faculty Members from Three Science Departments}

\begin{table}[h]
\caption{Total citations and $H$-indices of forty-eight University of South Carolina faculty members from three departments, with $C$ being total citations and $H$ the $H$-Index. The data was obtained from Google Scholar in November 2026.}
\label{table-USC data}
\begin{center}
\begin{tabular}{ccc|ccc} \hline\hline
 Fac \#  &    $C$ & $H$ & Fac \#  &    $C$ & $H$ \\ \hline\hline
1   &       4497  &   33 & 25    &      960   &  14 \\
2   &       2030  &   28 & 26    &      762   &  16 \\
3    &      1888  &   19 & 27     &    1428   &  16 \\
4    &       584  &   13 & 28      &    404   &  10 \\
5    &      1419  &   20 & 29      &    841   &  15 \\
6    &       316   &  11 & 30    &     9736   &  50 \\
7    &       319   &   8 & 31     &    3698   &  27 \\
8    &      1034   &  17 & 32      &     90   &   4 \\
9     &      374   &   8 & 33     &    3102   &  30 \\
10    &     1483   &  17 & 34     &    1011   &  14 \\
11    &      588  &  12 & 35     &   21458   &  83 \\
12    &      128  &    7 & 36    &     3021   &  29 \\
13    &       68  &    3 & 37    &    17211   &  66 \\
14    &     1378  &   11 & 38    &     1785   &  23 \\
15    &     1169  &    8 & 39    &     3563   &  34 \\
16    &    12390  &   32 & 40    &     1457   &  20 \\
17    &     8821  &   47 & 41     &    3340   &  35 \\
18    &     4111  &   34 & 42     &   19237   &  71 \\
19    &     3317  &   22 & 43     &   16083   &  44 \\
20    &     2162  &   19 & 44     &   14832   &  51 \\
21     &    1188  &   18 & 45     &   28192   &  89 \\
22    &      988  &   16 & 46     &    1977   &  27 \\
23    &     2929  &   31 & 47     &   18957   &  76 \\
24    &      534  &   12 & 48      &   2977   &  18  \\ \hline\hline
\end{tabular}
\end{center}
\end{table}

\end{appendices}

\end{document}